\documentclass{article} 
\usepackage{iclr2027_conference,times}

\usepackage[utf8]{inputenc}
\usepackage[T1]{fontenc}
\usepackage{hyperref}
\usepackage{url}
\usepackage{booktabs}
\usepackage{amsfonts}
\usepackage{nicefrac}
\usepackage{microtype}
\usepackage{xcolor}
\usepackage{array}
\usepackage{amsmath}
\usepackage{amssymb}
\usepackage{amsthm}
\usepackage{mathtools}
\usepackage{mathrsfs}
\usepackage{bm}
\usepackage{makecell}
\usepackage{cancel}
\usepackage{multirow}
\usepackage{caption}
\usepackage{subcaption}
\usepackage{etoolbox}
\newcommand{\compactdisplay}{\small\setlength{\abovedisplayskip}{3pt plus 1pt minus 1pt}\setlength{\belowdisplayskip}{3pt plus 1pt minus 1pt}\setlength{\abovedisplayshortskip}{0pt}\setlength{\belowdisplayshortskip}{2pt}}
\AtBeginEnvironment{equation}{\compactdisplay}
\AtBeginEnvironment{equation*}{\compactdisplay}
\AtBeginEnvironment{align}{\compactdisplay}
\AtBeginEnvironment{align*}{\compactdisplay}
\AtBeginEnvironment{gather}{\compactdisplay}
\AtBeginEnvironment{multline}{\compactdisplay}
\usepackage{graphicx}
\usepackage{enumitem}
\usepackage{wrapfig}
\usepackage{pifont}
\usepackage{colortbl}
\usepackage{float}
\usepackage{algorithm}
\usepackage{algpseudocode}
\usepackage{tabularx}
\usepackage{tcolorbox}
\usepackage{fontawesome5}
\usepackage{soul}
\usepackage{mdframed}
\usepackage{listings}
\usepackage{arydshln}
\tcbuselibrary{skins,breakable,listings}

\definecolor{takeawaybg}{RGB}{240,246,250}
\definecolor{takeawayrule}{RGB}{30,90,130}
\definecolor{panelbg}{RGB}{233,237,241}
\definecolor{bestcolor}{RGB}{232,245,233}
\definecolor{secondcolor}{RGB}{255,243,224}
\definecolor{headercolor}{RGB}{63,81,181}
\definecolor{lightgray}{RGB}{245,245,245}

\theoremstyle{plain}
\newtheorem{theorem}{Theorem}[section]

\newtheorem{corollary}[theorem]{Corollary}
\theoremstyle{definition}

\theoremstyle{remark}

\title{IMPRINT: Rethinking Retrieval for\\Long-Term Conversational Agent Memory}

\author{Yilin Zhang, Chunyu Wei\thanks{Corresponding author: \texttt{weichunyu@ruc.edu.cn}}, Yueguo Chen\\
Renmin University of China, Beijing, China \\
\texttt{weichunyu@ruc.edu.cn}}

\iclrfinalcopy 

\begin{document}

\maketitle

\begin{abstract}
\looseness=-1 Long-term memory systems for conversational agents differ in how they organize memory but share one retrieval primitive: dense embeddings ranked by cosine similarity. We argue that this primitive, not the memory structure, is the bottleneck, because personal recall hinges on rare user-specific identifiers whose exact identity mean pooling averages away. We reframe recall as \emph{imprint-following}, where each rare token is a trace pointing back to its source session, and instantiate it in \textbf{IMPRINT}, whose single \emph{Token Profile Table} serves as an IDF-weighted inverted index and drives an online consolidation pool, with no retrieval training, no LLM calls at indexing, and no GPU at query time. We prove that rarity-weighted exact matching keeps a separation margin independent of the retrieval-unit length, whereas the dense margin decays as $L^{-1/2}$; the same result explains why session-level sparse retrieval was dismissed by prior work. On LoCoMo (27 sessions) and LongMemEval (500 sessions), IMPRINT beats the strongest prior memory system by up to +15.8 Recall@3 and +3.9 QA-F1, outperforms dense retrieval under an identical pipeline, and produces the best answers on LoCoMo.~\footnote{Code is available at Supplementary Material.}
\end{abstract}

\section{Introduction}
\label{sec:introduction}

\looseness=-1 Long-term conversational agents must remember what users tell them across hundreds of dialogue sessions and surface that information on demand. As interaction histories grow, the quality of this \emph{personal memory recall} increasingly determines the user experience.

A growing literature on agent memory has responded with increasingly elaborate designs, spanning hierarchical summaries~\citep{zhong2024memorybank}, knowledge graphs~\citep{gutierrez2024hipporag}, structured note linking~\citep{xu2026amem}, multi-granularity routing~\citep{xu2026memgas}, and tree-structured recursive summarization~\citep{sarthi2024raptor}. These systems differ sharply in how they \emph{organize} memory, yet they converge on a single design choice at the retrieval stage: encode each memory unit as a dense embedding and rank by cosine similarity. The implicit assumption is that long-term memory recall is fundamentally a semantic-matching problem.

\begin{figure}[t]
  \centering
  \begin{minipage}[b]{0.585\textwidth}
    \centering
    \includegraphics[width=\linewidth]{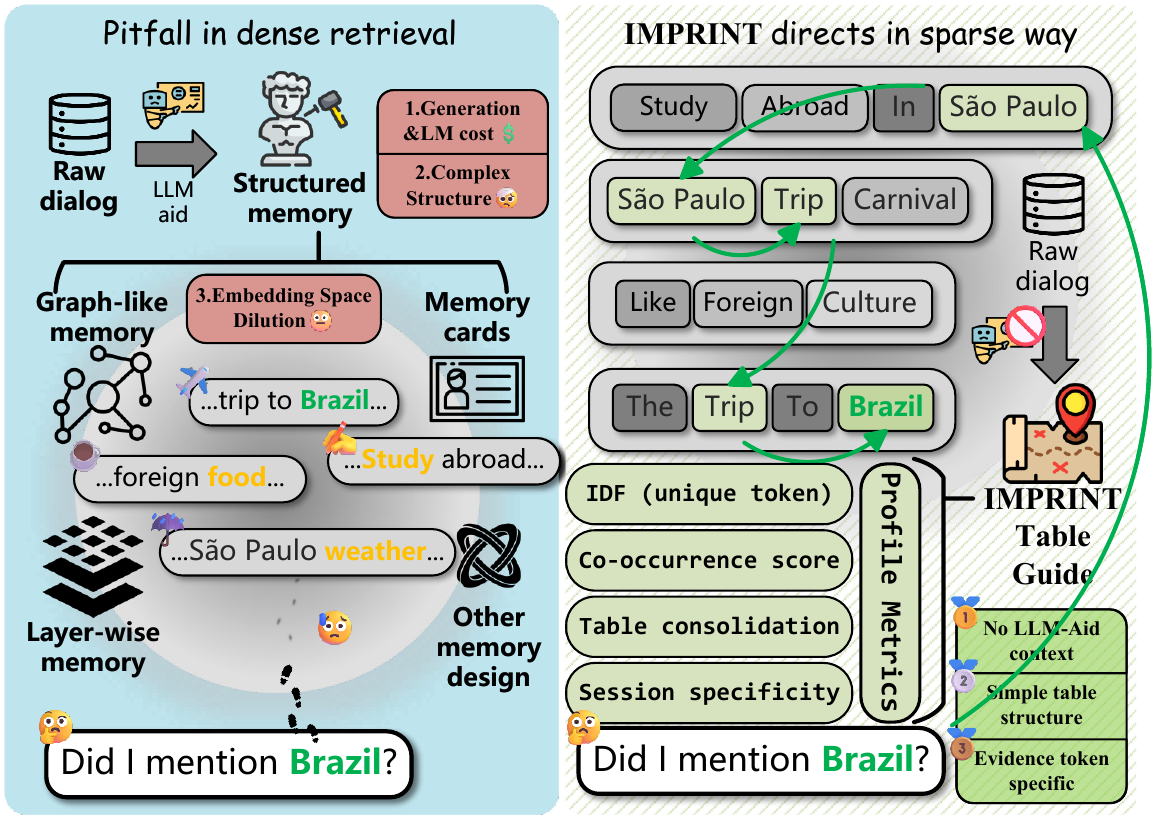}
  \end{minipage}\hfill
  \begin{minipage}[b]{0.395\textwidth}
    \centering
    \includegraphics[width=\linewidth]{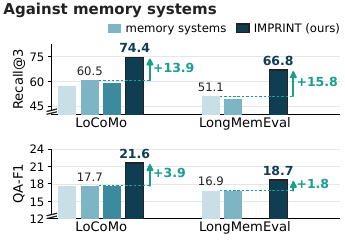}\\[0.3ex]
    \includegraphics[width=\linewidth]{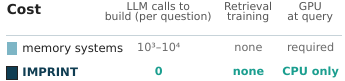}
  \end{minipage}
  \vspace{-1ex}
  \caption{\textbf{IMPRINT at a glance.} \textbf{Left:} dense memory systems dilute imprints. \textbf{Middle:} Token Profile Table lookup. \textbf{Right:} gains over memory systems without LLM, training or query-time GPU.}
  \vspace{-2ex}
  \label{fig:illustration}
\end{figure}

\looseness=-1 This assumption mischaracterizes what personal memory actually retrieves. Dense embeddings project rare, user-specific identifiers (proper nouns, dates, place names) into continuous semantic neighborhoods where their unique fingerprints are averaged away (Figure~\ref{fig:illustration}, left). The unresolved issue is therefore not the \emph{structure} of memory but its \emph{retrieval primitive}: however elaborately memory is organized, the final ranking step dilutes the rare token signals on which recall depends.

This observation motivates a simple but powerful reframing: treat each rare token as an \emph{imprint}, a distinctive trace that points to the original session, so that recall reduces to \emph{following these imprints to their source}. We instantiate this idea in \textbf{IMPRINT} (\emph{IDF-Modulated Profiles of Rare Interaction-\(n\)gram Tokens}), which scores sessions by IDF-weighted exact-token overlap with the query, letting rare tokens dominate while common tokens contribute nothing at all. The mechanism preserves the exact identity of the user's words rather than projecting them into a semantic neighborhood populated by distractors, and it requires no retrieval-specific training and no LLM-driven structuring: the index is a table of token statistics that grows incrementally as the conversation proceeds.

Two issues stand in the way. \textbf{Challenge 1: imprint dilution.} A rare token is only useful if it is not drowned out by the rest of the unit it sits in. In a mean-pooled dense embedding its contribution is divided among all $L$ tokens of the unit, so the margin that separates the source session from a distractor shrinks as $L^{-1/2}$ (Theorem~\ref{thm:granularity-scoring}); a classical sparse scorer tested on whole sessions suffers a similar dilution from common terms, which is why prior work dismissed sparse retrieval. \textbf{Challenge 2: verbose context.} Even accurate retrieval returns long, noisy dialogue that obscures the key facts.

To address imprint dilution, IMPRINT maintains a \emph{Token Profile Table} of per-token rarity statistics and scores a session by the rarity-weighted exact overlap of its tokens with the query: common tokens contribute nothing, so a rare imprint keeps a separation margin that does not decay with the length of the retrieval unit (Theorem~\ref{thm:granularity-scoring}), and the index can operate at the session level without losing turn-level precision. The same lens explains a historical negative result: dense scoring recovers only with turn-level units, and so, empirically, does BM25, so sparse retrieval was dismissed not because matching exact tokens is wrong, but because it was weighted and segmented wrongly (\S\ref{sec:exp-granularity}).

To address verbose context, IMPRINT introduces \textbf{statistical consolidation}, where the same Token Profile Table drives online merging. When a new turn is similar enough to an existing memory unit, they are merged and pruned by a four-factor score combining IDF and session specificity with a consolidation count and a co-occurrence richness. At generation, these consolidated entries are placed ahead of the raw dialogue as importance-weighted, deduplicated context, so that the rare identifiers the generator needs are the first thing it sees.

\textbf{Contributions.} (1) We characterize personal memory recall as \emph{imprint-following} and prove that rarity-weighted exact matching keeps a separation margin independent of the unit length while mean-pooled dense scoring decays as $L^{-1/2}$; with our granularity study, this explains why session-level sparse retrieval was prematurely dismissed. (2) The \emph{Token Profile Table} serves as both an IDF-weighted inverted index and the driver of online consolidation; it is built incrementally, never re-processes past sessions, and needs no learned retriever, knowledge graph, or LLM-based memory extraction. (3) On LoCoMo and LongMemEval, IMPRINT improves over the strongest prior memory system by up to +15.8 Recall@3 and +3.9 QA-F1 with no training and no GPU at query time, outperforms turn-level Contriever and the BM25\,+\,Contriever hybrid under an identical pipeline, and on LoCoMo turns its consolidated units into the best answers of any retriever we compare.

\section{Related Work}
\label{sec:related}

\textbf{Memory systems for conversational agents.}
Persistent memory for LLM agents~\citep{hu2025memory_age_agents,zhang2024memory_survey} has been organized as OS-style hierarchies~\citep{packer2023memgpt,kang2025memoryos}, extracted facts~\citep{chhikara2025mem0,xu2026amem}, forgetting curves~\citep{zhong2024memorybank}, compressed or staged stores~\citep{liu2026simplemem,fang2025lightmem,nan2025nemori}, knowledge graphs~\citep{gutierrez2024hipporag,gutierrez2025hipporag2,anokhin2024arigraph,edge2024graphrag,guo2025lightrag,wu2025sgmem}, trees~\citep{sarthi2024raptor,rezazadeh2025memtree}, and multi-granularity routing~\citep{xu2026memgas}; other lines train the memory policy~\citep{yu2026memagent,yan2025memoryr1,wang2025memalpha,wang2025awm,zhao2024expel,fang2025memp} or replace external memory by long context and compression~\citep{bulatov2022rmt,wang2024memoryllm,lee2024readagent,ge2024icae,jiang2023llmlingua,pan2024llmlingua2,jiang2024longllmlingua,bai2024longbench,fountas2025emllm}, and cognitive theories of memory inform the framing~\citep{atkinson1968shiffrin,tulving1972episodic,tulving2002episodic,baddeley2012working,kumaran2016cls,spens2024burgess}. Whatever the structure, all of these systems retrieve with dense embeddings, which is where IMPRINT intervenes.

\textbf{Sparse, dense, and hybrid retrieval.}
BM25~\citep{robertson2009bm25} stays competitive with dense retrievers zero-shot~\citep{thakur2021beir}; learned sparse models~\citep{dai2020deepct,formal2021splade,formal2021spladev2,gao2021coil} close the gap with supervision, and dense retrievers~\citep{karpukhin2020dpr,izacard2022contriever} back nearly every memory system within the RAG paradigm~\citep{lewis2020rag,asai2024selfrag}. In conversational memory, \citet{pan2025secom} first reported BM25 gains over dense retrieval on LoCoMo. IMPRINT is training-free, with term weights taken from corpus statistics alone. We evaluate on LoCoMo~\citep{maharana2024locomo} and LongMemEval~\citep{wu2025longmemeval}; MemoryAgentBench~\citep{hu2026memoryagentbench} offers a complementary multi-turn probe.

\section{Preliminary}
\label{sec:preliminary}
\textbf{Problem definition.}
A long-term conversational agent interacts with a user across $N$ chronologically ordered sessions $\mathcal{S} = \{S_1, S_2, \ldots, S_N\}$, where each session $S_i = (u_1^{(i)}, u_2^{(i)}, \ldots, u_{|S_i|}^{(i)})$ is an ordered sequence of dialogue turns. The full memory bank is $\mathcal{M} = \bigcup_{i=1}^{N} \{u_j^{(i)} : 1 \leq j \leq |S_i|\}$. Given a query $q$, the \emph{retrieval} task returns the top-$k$ sessions: $\mathcal{S}_k(q) = \operatorname*{arg\,top\text{-}k}_{S \in \mathcal{S}} \; s(q, S)$, where $s(q, S)$ is a query-session scoring function. The \emph{generation} task then produces an answer $\hat{a} = g(q, \mathcal{S}_k(q))$.

\textbf{Tokenization.}
We tokenize every turn with a fixed tokenizer $\mathcal{T}$ that maps a string to a multiset of tokens from vocabulary $\mathcal{V}$. For a turn $u$, $\mathcal{T}(u) \subseteq \mathcal{V}$ denotes its token multiset; for the query $q$, $\mathcal{T}(q) = \{t_1, \ldots, t_m\}$ denotes its (typically deduplicated) token set. All sparse statistics are computed with respect to this single tokenizer.

\textbf{Dense baseline.}
We consider a standard dense retriever $\phi:\mathcal{V}^* \to \mathbb{R}^d$ that maps a string to a $d$-dimensional embedding. The dense session score is
\begin{equation}
    \small{
    s_{\text{dense}}(q, S_i) = \cos\!\bigl(\phi(q), \phi(S_i)\bigr) = \frac{\phi(q)^{\!\top}\phi(S_i)}{\lVert \phi(q)\rVert \, \lVert \phi(S_i)\rVert}.
    }
    \label{eq:dense}
\end{equation}
This is the retrieval primitive shared by essentially all prior agent memory systems~\citep{zhong2024memorybank, gutierrez2024hipporag, xu2026amem, xu2026memgas}, and the object that imprint-following replaces.
\section{Method}
\label{sec:method}

\begin{figure}[h]
  \centering
  \includegraphics[width=0.85\textwidth]{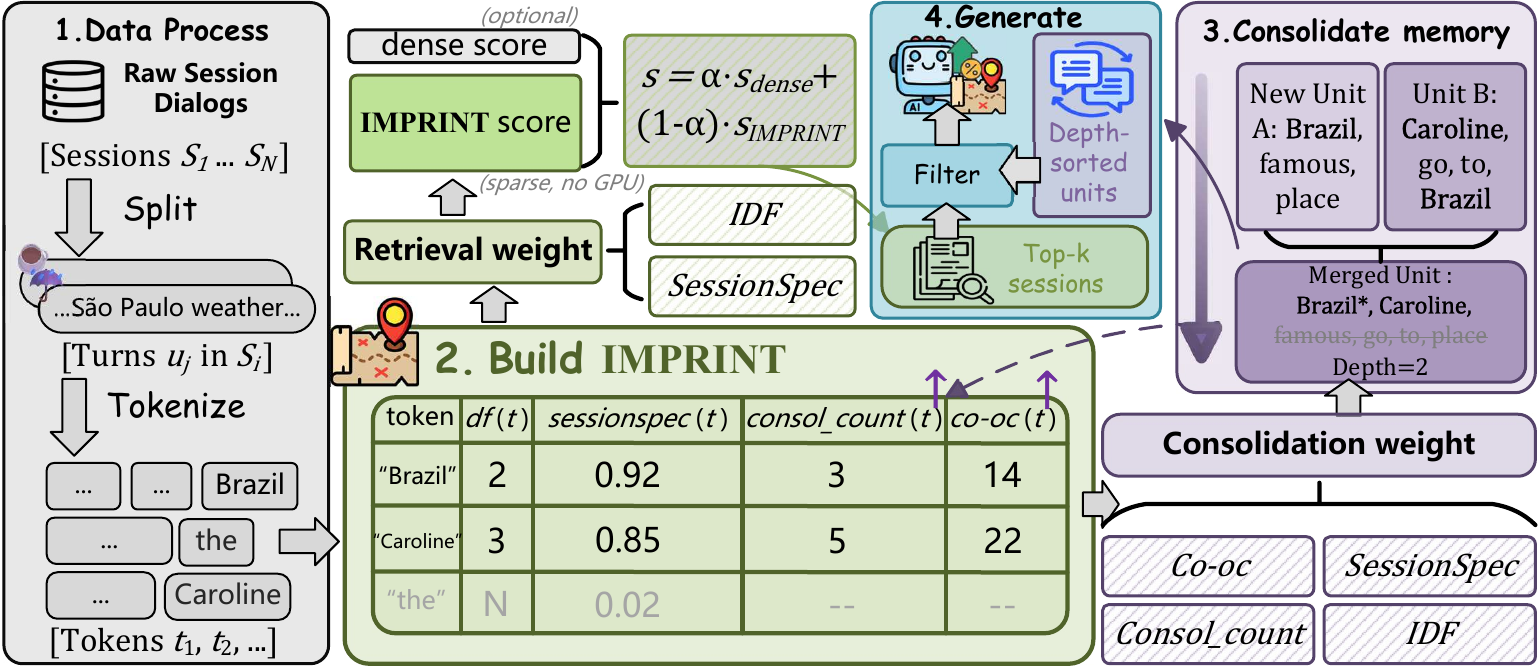}
  \caption{\textbf{Pipeline of IMPRINT.} The Token Profile Table records four token statistics: two define the retrieval weight (Eq.~\ref{eq:weight-retrieval}); all four define the consolidation weight (Eq.~\ref{eq:weight-consolidation}).}
  \label{fig:method}
\end{figure}

IMPRINT is built around a single data structure, the \emph{Token Profile Table} $\mathcal{P}$, that simultaneously serves as an inverted index for retrieval and as a statistical driver for memory consolidation. Figure~\ref{fig:method} illustrates the pipeline. The remainder of this section formalizes each component: \S\ref{sec:method-table} defines the four token statistics in $\mathcal{P}$; \S\ref{sec:method-retrieval} derives the retrieval scoring function; \S\ref{sec:method-pool} describes the consolidation mechanism; \S\ref{sec:method-generation} specifies the generation pipeline.

\subsection{The Token Profile Table}
\label{sec:method-table}

The Token Profile Table $\mathcal{P}: \mathcal{V} \to \mathbb{R}^4$ associates each token $t \in \mathcal{V}$ with four statistics: $\mathcal{P}(t) = (\mathrm{df}(t),\; \mathrm{sess}(t),\; \kappa(t),\; \mathcal{N}(t))$, where $\mathrm{df}(t) \in \mathbb{N}$ is the \emph{document frequency} (number of distinct sessions containing $t$, i.e.\ $|\mathrm{sess}(t)|$); $\mathrm{sess}(t) \subseteq \{1, \ldots, N\}$ is the \emph{session index set}; $\kappa(t) \in \mathbb{N}$ is the \emph{consolidation count} (times $t$ has been retained across pool merges); and $\mathcal{N}(t) \subseteq \mathcal{V}$ is the \emph{co-occurrence neighborhood} (tokens sharing at least one turn with $t$). We also write $\mathrm{tf}(t, S_i) = \sum_{j} \mathbb{1}[t \in \mathcal{T}(u_j^{(i)})] \cdot \#(t, u_j^{(i)})$ for the term frequency of $t$ in session $S_i$.

\textbf{Incremental construction.}
For each newly arrived turn $u_j^{(i)}$, we update $\mathcal{P}$ in $O(|\mathcal{T}(u_j^{(i)})|)$ time:
\begin{equation}
    \small{
    \mathrm{sess}(t) \mathrel{\cup}= \{i\}, \qquad \mathrm{tf}(t, S_i) \mathrel{+}= \#(t, u_j^{(i)}), \qquad \mathcal{N}(t) \mathrel{\cup}= \mathcal{T}(u_j^{(i)}) \setminus \{t\}, \qquad \forall\, t \in \mathcal{T}(u_j^{(i)}).
    }
    \label{eq:incremental}
\end{equation}
The consolidation count $\kappa(t)$ is updated separately during pool merging (\S\ref{sec:method-pool}). Construction is strictly incremental: past sessions are never reprocessed.

\looseness=-1 \textbf{Derived imprint statistics.}
From $\mathrm{df}$ and $\mathrm{sess}$ we derive two scalars; the first is the IDF:
\begin{equation}
    \small{
    \mathrm{IDF}(t) = \log\frac{N+1}{\mathrm{df}(t)+1},
    }
    \label{eq:idf}
\end{equation}
which grows as $t$ becomes rarer across sessions; a token present in every session receives $\mathrm{IDF}(t)=0$. The second is the \emph{session specificity}, derived from the binary entropy of the session-incidence proportion $p(t) = |\mathrm{sess}(t)|/N$:
\begin{equation}
    \small{
    \mathrm{SessSpec}(t) = 1 - \frac{H_b(p(t))}{\log 2}, \qquad H_b(p) = -p\log p - (1-p)\log(1-p).
    }
    \label{eq:sessspec}
\end{equation}
$\mathrm{SessSpec}(t) \in [0, 1]$ is minimized at $p(t) = 1/2$ (maximum uncertainty) and maximized at $p(t) \in \{0, 1\}$; the $p(t)\to1$ branch is neutralized by the IDF factor, which is exactly $0$ for a token present in every session, so the product below rewards tokens concentrated in few sessions; both statistics are parameter-free.

\subsection{Imprint-Following Retrieval}
\label{sec:method-retrieval}

\textbf{Retrieval weight.}
Combining rarity and session-distribution concentration multiplicatively:
\begin{equation}
    \small{
    w(t) = \mathrm{IDF}(t) \times \rho(t), \qquad \rho(t) = \frac{1 + \mathrm{SessSpec}(t)}{2}.
    }
    \label{eq:weight-retrieval}
\end{equation}
A token must be rare in both senses to receive a large weight. The rescaling $\rho(t) \in [1/2, 1]$ ensures session specificity acts as a bonus multiplier rather than a gate, adding no tunable hyperparameter.

\textbf{Sparse session score.}
Given query $q$ with token set $\mathcal{T}(q)$, the session $S_i$ imprint-following score is:
\begin{equation}
    \small{
    s_{\textsc{Imprint}}(q, S_i) = \sum_{t \in \mathcal{T}(q)} w(t) \cdot \log\bigl(1 + \mathrm{tf}(t, S_i)\bigr).
    }
    \label{eq:sparse-score}
\end{equation}
Rare query tokens with strong imprints dominate the sum and pull their source sessions to the top; term frequencies are accumulated at the session level from turn-level units, and \S\ref{sec:theory} shows that the resulting margin does not depend on the length of the unit over which they are aggregated. Evaluation proceeds by posting-list lookup with cost $O(\sum_{t \in \mathcal{T}(q)} |\mathrm{sess}(t)|)$ and no neural inference.

\textbf{Optional dense complement.}
The sparse score can be blended with a dense score. Consistent with \S\ref{sec:theory}, which shows that mean-pooled dense scoring needs short units, the dense channel scores individual turns and max-pools them to their session, $s_{\text{dense}}(q,S_i)=\max_{u\in S_i}\cos(\phi(q),\phi(u))$. We min-max normalize each score over the candidate set $\mathcal{S}$:
\begin{equation}
    \small{
    \tilde{s}(q, S_i) = \frac{s(q, S_i) - \min_j s(q, S_j)}{\max_j s(q, S_j) - \min_j s(q, S_j)},
    }
    \label{eq:normalize}
\end{equation}
and combine with a single mixing coefficient $\alpha \in [0, 1]$:
\begin{equation}
    \small{
    s(q, S_i) = \alpha \cdot \tilde{s}_{\text{dense}}(q, S_i) + (1 - \alpha) \cdot \tilde{s}_{\textsc{Imprint}}(q, S_i).
    }
    \label{eq:combine}
\end{equation}
Setting $\alpha = 0$ recovers pure imprint-following; $\alpha = 1$ recovers the dense baseline. We use $\alpha = 0.3$ throughout. Because $s_{\textsc{Imprint}}$ depends only on $\mathcal{P}$ and shares no state with other components, it can also augment an arbitrary external memory system $\mathcal{A}$:
\begin{equation}
    \small{
    s_{\mathcal{A} + \textsc{Imprint}}(q, S_i) = \alpha \cdot \tilde{s}_{\mathcal{A}}(q, S_i) + (1 - \alpha) \cdot \tilde{s}_{\textsc{Imprint}}(q, S_i),
    }
    \label{eq:augment}
\end{equation}
making IMPRINT a drop-in sparse complement requiring no retraining or architectural coupling.

\subsection{Statistical Consolidation and the Memory Pool}
\label{sec:method-pool}

\textbf{Pool entries.}
The consolidated memory pool $\mathcal{C}$ contains entries $e = (T_e, R_e, \sigma_e, d_e)$, where $T_e \subseteq \mathcal{V}$ is the retained token set, $R_e$ is the raw source text, $\sigma_e \in \{1, \ldots, N\}$ is the source-session index, and $d_e \in \mathbb{R}_{\ge 0}$ is the \emph{consolidation depth} (initialized to $0$, incremented by $\delta=0.5$ on each merge). Each entry has an IDF-weighted embedding:
\begin{equation}
    \small{
    \phi(e) = \frac{1}{\sum_{t \in T_e} \mathrm{IDF}(t)} \sum_{t \in T_e} \mathrm{IDF}(t) \cdot h(t),
    }
    \label{eq:pool-embedding}
\end{equation}
where $h(t)$ is the dense encoder's hidden state for token $t$.

\looseness=-1 \textbf{Online merge rule.}
Each new turn $u_j^{(i)}$ forms a candidate entry $e_{\text{new}}$ with nearest neighbor $e^{\star} = \arg\max_{e \in \mathcal{C}} \cos\bigl(\phi(e_{\text{new}}), \phi(e)\bigr)$ in $\mathcal{C}$.
If $\cos(\phi(e_{\text{new}}), \phi(e^{\star})) > \tau$ ($\tau = 0.75$), they are merged:
\begin{equation}
    \small{
    T_{e^{\prime}} = \mathrm{Prune}(T_{e_{\text{new}}} \cup T_{e^{\star}}), \qquad R_{e^{\prime}} = R_{e^{\star}} \,\Vert\, R_{e_{\text{new}}}, \qquad d_{e^{\prime}} = d_{e^{\star}} + \delta,
    }
    \label{eq:merge}
\end{equation}
where $\Vert$ denotes text concatenation. For every token $t \in T_{e_{\text{new}}} \cup T_{e^{\star}}$, $\kappa(t) \mathrel{+}= 1$. Otherwise, $e_{\text{new}}$ is added to $\mathcal{C}$ unchanged. Consolidation is thus a streaming operation: each turn triggers exactly one nearest-neighbor lookup and at most one merge. Two remarks. The merge test is a \emph{unit-to-unit} near-duplicate decision, for which whole-unit semantic similarity over IDF-weighted token states is the appropriate signal; it is not the query-to-session recall step whose dilution \S\ref{sec:introduction} criticizes. And consolidation never changes the ranking: $\kappa$ enters only the retention weight, so Table~\ref{tab:main}'s retrieval columns are identical with or without it, and its effect is confined to the generation context (\S\ref{sec:method-generation}).

\textbf{Four-factor consolidation weight.}
\looseness=-1 Pruning extends the retrieval weight with two relational factors:
\begin{equation}
    \small{
    w_{\text{cons}}(t) = \underbrace{w(t)}_{\text{retrieval}} \times \underbrace{(1 + \beta_c\, c(t))}_{\text{reinforcement}} \times \underbrace{(1 + \beta_r\, r(t))}_{\text{co-occurrence richness}},
    }
    \label{eq:weight-consolidation}
\end{equation}
where the bonuses are bounded saturating functions:
\begin{equation}
    \small{
    c(t) = 1 - \frac{1}{1 + \kappa(t)} \in [0, 1), \qquad r(t) = \min\!\left(\frac{|\mathcal{N}(t)|}{C_{\max}}, 1\right) \in [0, 1],
    }
    \label{eq:cr-factors}
\end{equation}
with a fixed saturation point $C_{\max}=20$ and dampening coefficients $\beta_c=0.3$, $\beta_r=0.2$. Both factors are bounded in $[0, 1]$, so $w_{\text{cons}}(t)$ ranges from $w(t)$ to at most $1.56 \cdot w(t)$. Consolidation thus retains tokens that are rare, repeatedly re-encountered, and connected to diverse contexts.

\textbf{Pruning operator.}
Given a merged token set and a fixed capacity $K_{\max}=120$ (pruning is triggered only when the merged set exceeds it):
\begin{equation}
    \small{
    \mathrm{Prune}(T \cup T^{\prime}) = \operatorname*{arg\,top\text{-}K_{\max}}_{t \in T \cup T^{\prime}} \; w_{\text{cons}}(t).
    }
    \label{eq:prune}
\end{equation}

\looseness=-1 The same Token Profile Table feeds two different weight formulas: two factors for retrieval and four for consolidation. Retrieval benefits from per-token independence, so strong imprints are not contaminated by neighbors' statistics; consolidation benefits from relational reinforcement, so tokens seen repeatedly across contexts persist. One $\mathcal{P}$ thus serves both roles without interference.

\subsection{Generation with Consolidated Context}
\label{sec:method-generation}

At query time, after retrieval returns $\mathcal{S}_k(q)$, we collect the \emph{consolidated} pool entries whose source sessions intersect $\mathcal{S}_k(q)$, i.e.\ entries that have been merged at least twice and thus span at least three turns ($d_e \ge 1$ with $\delta=0.5$; at most five per session): $\mathcal{C}_k(q) = \{e \in \mathcal{C} : \sigma_e \cap \mathcal{S}_k(q) \neq \emptyset,\ d_e \ge 1\}$, and order them by consolidation depth in descending order: $\pi(q) = (e_{(1)}, e_{(2)}, \ldots)$ with $d_{e_{(1)}} \geq d_{e_{(2)}} \geq \cdots$ (de-duplicated, at most $U_{\max}=60$ texts). The generation context concatenates depth-ordered pool source texts followed by raw retrieved sessions as supplementary context:
\begin{equation}
    \small{
    \mathrm{Ctx}(q) = \underbrace{R_{e_{(1)}} \,\Vert\, \cdots \,\Vert\, R_{e_{(|\mathcal{C}_k(q)|)}}}_{\text{consolidated, depth-ordered}} \;\Vert\; \underbrace{S_{i_1} \,\Vert\, \cdots \,\Vert\, S_{i_k}}_{\text{raw retrieved sessions}}.
    }
    \label{eq:context}
\end{equation}
Pool entries with higher depth, those most reinforced by repeated user mentions, are placed earliest where the generator's attention budget is largest.

\textbf{Filter--generate pipeline.}
\looseness=-1 Following~\citet{xu2026memgas}, we adopt a two-stage generator $g = g_{\text{gen}} \circ g_{\text{filt}}$. The filter stage extracts query-relevant evidence: $z = g_{\text{filt}}(q, \mathrm{Ctx}(q))$, and the generation stage produces the final answer: $\hat{a} = g_{\text{gen}}(q, z)$. The generation prompt is shared with every baseline, and the filter prompt differs from the baselines' only by the additional \emph{Memory Units} block that exposes the pool (App.~\ref{app:impl:prompts}), so any improvement is attributable to the context, not to prompt engineering.

\textbf{Implementation details.}
We use the Contriever tokenizer for $\mathcal{T}$ and frozen Contriever hidden states for $h$ and the dense channel. The merge threshold $\tau = 0.75$, depth increment $\delta=0.5$, mixing coefficient $\alpha = 0.3$, and affine floor $1/2$ are fixed across all experiments and datasets. IMPRINT's scoring introduces no learned parameters and requires no retrieval-specific training: the sparse channel runs on CPU, and the only neural components are the frozen off-the-shelf encoder and the generator shared with all baselines.
\section{Theoretical Analysis}
\label{sec:theory}

We formalize why rarity-weighted scoring separates a target unit from distractors in a way that does not decay with the length of the retrieval unit, whereas mean-pooled dense scoring does. Extended discussion, the multi-imprint case, and the role of session specificity are deferred to App.~\ref{app:theory}.

\paragraph{Setup.}

\looseness=-1 Units are blocks of $L$ i.i.d.\ tokens from a background distribution $\mu$ ($L=L_S$ for session-level, $L\ll L_S$ for turn-level scoring); the memory holds $M$ candidate units. The query carries one \emph{imprint} $t^{\star}$ with $\mu(t^{\star})=\varepsilon\ll1$ (several imprints: App.~\ref{app:multi-imprint}); the \emph{target} $u^{+}$ has $t^{\star}$ planted in one slot, a \emph{distractor} $u^{-}$ contains it only by chance, with probability at most $\varepsilon L$. $s_{\textsc{Imp}}$ is Eq.~\eqref{eq:sparse-score} restricted to $t^{\star}$, with $w(t^{\star})>0$ computed from the realized memory (Eqs.~\eqref{eq:idf}--\eqref{eq:weight-retrieval}). For the dense rule, $s_{\text{dense}}(q,u)=\langle h^{\star},\phi(u)\rangle/\lVert\phi(u)\rVert$ with $\phi(u)=\frac1L\sum_i h_i$, where the planted slot has $h_i=h^{\star}$ and all other slot vectors are i.i.d.\ uniform on $\mathbb{S}^{d-1}$ (chance copies of $t^{\star}$ change the margin by $O(\varepsilon)$ and are neglected). This \emph{bag-of-random-vectors} model has no semantic structure by design: it measures how much of a rare identifier survives mean pooling, not how embeddings confuse related topics.

\begin{theorem}[Length-robust imprint margin]
\label{thm:granularity-scoring}
\textup{(a) Imprint scoring.} For every distractor that does not contain $t^{\star}$,
\begin{equation}
    s_{\textsc{Imp}}(q,u^{+})-s_{\textsc{Imp}}(q,u^{-})\;\ge\;w(t^{\star})\log 2\;>\;0
    \qquad\text{for every } L,
    \label{eq:thm-imp}
\end{equation}
and the target is outranked only by distractors that contain $t^{\star}$ by chance, whose expected number is at most $M\varepsilon L$. \textup{(b) Dense scoring.} With probability $1-e^{-\Omega(d)}$ over the embeddings,
\begin{equation}
    \mathbb{E}\bigl[s_{\text{dense}}(q,u^{+})-s_{\text{dense}}(q,u^{-})\bigr]
    = \frac{1}{\sqrt{L}}\bigl(1+O(d^{-1/2})\bigr),
    \qquad
    \operatorname{sd}\bigl[s_{\text{dense}}(q,u^{-})\bigr]=\Theta(d^{-1/2}),
    \label{eq:thm-dense}
\end{equation}
so the margin-to-noise ratio of the dense rule is $\Theta(\sqrt{d/L})$ and decreases with the unit length, whereas that of the imprint rule is infinite (zero noise against non-matching distractors) at every $L$.
\end{theorem}

\begin{proof}[Proof sketch]
\looseness=-1 (a) Restricted to $t^{\star}$, $s_{\textsc{Imp}}(q,u)=w(t^{\star})\log(1+\mathrm{tf}(t^{\star},u))$; the target has $\mathrm{tf}\ge1$ and a non-matching distractor has $\mathrm{tf}=0$, and a union bound over $M$ units of $L$ slots bounds the expected number of chance matches. (b) The planted slot contributes $1/L$ to $\langle h^{\star},\phi(u^{+})\rangle$, the other slots are zero-mean, and $\lVert\phi(u)\rVert$ concentrates at $L^{-1/2}$ because the slot vectors are independent and isotropic; a distractor's numerator is a mean of $L$ terms of variance $1/d$, i.e.\ $(Ld)^{-1/2}$ before and $d^{-1/2}$ after normalization. Full proof in App.~\ref{app:proof}.
\end{proof}

\begin{table}[t]
\centering
\caption{\textbf{Main results.} Best in \textbf{bold}, second best \underline{underlined}; $\textcolor{takeawayrule}{\Delta}$: gain over the strongest baselines.}
\label{tab:main}
\vspace{-1.6ex}
\footnotesize
\setlength{\tabcolsep}{3.5pt}
\renewcommand{\arraystretch}{0.97}
\resizebox{\linewidth}{!}{
\begin{tabular}{l cccccc ccccc}
\toprule
& \multicolumn{6}{c}{\textbf{Retrieval}} & \multicolumn{5}{c}{\textbf{Generation}} \\
\cmidrule(lr){2-7}\cmidrule(lr){8-12}
\textbf{Method} & R@3 & N@3 & R@5 & N@5 & R@10 & N@10 & F1 & B-4 & R-1 & R-L & BS \\
\midrule
\multicolumn{12}{>{\columncolor{panelbg}}c}{\textbf{\textsc{LoCoMo}}} \\
Contriever & 49.90 & 52.15 & 58.26 & 56.29 & 71.80 & 60.92 & 15.66 & 2.67 & 16.01 & 15.00 & 84.65 \\
BM25 & 59.11 & 61.28 & 65.06 & 64.14 & 74.42 & 67.42 & 17.16 & 3.81 & 17.61 & 16.74 & 84.98 \\
MPC & 49.50 & 51.47 & 57.45 & 55.53 & 71.85 & 60.47 & 14.81 & 1.99 & 15.10 & 14.13 & 84.43 \\
RecurSum & 47.23 & 48.99 & 59.01 & 54.58 & 74.97 & 60.07 & 9.14 & 0.99 & 9.82 & 8.98 & 83.45 \\
SeCom & 55.24 & 57.90 & 64.80 & 62.36 & 78.30 & 66.97 & 13.79 & 2.30 & 14.28 & 13.30 & 84.04 \\
HippoRAG\,2$^\dagger$ & \underline{60.52} & \underline{62.33} & \underline{70.69} & \underline{66.99} & \underline{82.02} & \underline{70.89} & \underline{17.68} & 3.65 & \underline{18.07} & \underline{17.02} & 85.03 \\
RAPTOR$^\dagger$ & 54.78 & 55.82 & 64.05 & 60.46 & 78.10 & 65.34 & 16.29 & 3.50 & 16.65 & 15.72 & 84.83 \\
A-Mem$^\dagger$ & 58.81 & 59.74 & 67.57 & 63.88 & 81.02 & 68.59 & 17.56 & \underline{3.83} & 17.96 & 16.95 & 85.05 \\
MemGAS & 57.30 & 58.76 & 67.32 & 63.62 & 81.82 & 68.42 & 17.66 & 3.61 & 18.00 & 16.99 & \underline{85.13} \\
\midrule
\rowcolor{takeawaybg} \textbf{IMPRINT} & \textbf{74.42} & \textbf{76.97} & \textbf{80.77} & \textbf{79.98} & \textbf{87.76} & \textbf{82.22} & \textbf{21.60} & \textbf{4.76} & \textbf{21.79} & \textbf{20.53} & \textbf{85.70} \\
\rowcolor{takeawaybg} \textcolor{takeawayrule}{$\Delta$} & \textcolor{takeawayrule}{+13.90} & \textcolor{takeawayrule}{+14.64} & \textcolor{takeawayrule}{+10.08} & \textcolor{takeawayrule}{+12.99} & \textcolor{takeawayrule}{+5.74} & \textcolor{takeawayrule}{+11.33} & \textcolor{takeawayrule}{+3.92} & \textcolor{takeawayrule}{+0.93} & \textcolor{takeawayrule}{+3.72} & \textcolor{takeawayrule}{+3.51} & \textcolor{takeawayrule}{+0.57} \\
\midrule
\multicolumn{12}{>{\columncolor{panelbg}}c}{\textbf{\textsc{LongMemEval}}} \\
Contriever & 44.26 & 56.11 & 53.40 & 59.44 & 65.96 & 62.74 & 11.88 & 1.66 & 12.56 & 11.02 & 83.28 \\
BM25 & 43.40 & 54.58 & 49.57 & 56.95 & 55.96 & 59.21 & 16.35 & 3.46 & 16.96 & 15.34 & 84.45 \\
MPC & 35.96 & 47.51 & 42.55 & 50.36 & 54.26 & 53.88 & 11.28 & 1.37 & 11.93 & 10.57 & 82.98 \\
RecurSum & 23.19 & 32.10 & 31.70 & 36.99 & 43.62 & 41.40 & 10.04 & 1.70 & 10.89 & 9.21 & 83.12 \\
SeCom & 44.26 & 56.61 & 55.32 & 60.76 & 66.60 & 63.78 & 11.33 & 1.79 & 12.03 & 10.49 & 83.36 \\
HippoRAG\,2$^\dagger$ & 49.57 & 60.45 & 57.45 & 63.82 & 67.87 & 66.79 & 16.84 & \textbf{3.83} & 17.60 & 15.87 & 84.67 \\
MemGAS & \underline{51.06} & \underline{61.36} & \underline{63.62} & \underline{66.07} & \underline{77.02} & \underline{69.46} & \underline{16.85} & 3.39 & \underline{17.60} & \underline{16.14} & \underline{84.69} \\
\midrule
\rowcolor{takeawaybg} \textbf{IMPRINT} & \textbf{66.81} & \textbf{74.66} & \textbf{77.02} & \textbf{77.96} & \textbf{84.04} & \textbf{80.08} & \textbf{18.68} & \underline{3.69} & \textbf{19.39} & \textbf{17.92} & \textbf{84.89} \\
\rowcolor{takeawaybg} \textcolor{takeawayrule}{$\Delta$} & \textcolor{takeawayrule}{+15.75} & \textcolor{takeawayrule}{+13.30} & \textcolor{takeawayrule}{+13.40} & \textcolor{takeawayrule}{+11.89} & \textcolor{takeawayrule}{+7.02} & \textcolor{takeawayrule}{+10.62} & \textcolor{takeawayrule}{+1.83} & \textcolor{takeawayrule}{-0.14} & \textcolor{takeawayrule}{+1.79} & \textcolor{takeawayrule}{+1.78} & \textcolor{takeawayrule}{+0.20} \\
\bottomrule
\end{tabular}
}
\vspace{-2ex}
\end{table}

\paragraph{Interpretation.}
The theorem compares margin to noise, the quantity that determines a ranking, and it holds irrespective of the min-max normalization of Eq.~\eqref{eq:normalize}, which rescales both scorers by a constant per query. The imprint margin does not depend on $L$, so IMPRINT can aggregate term frequencies at the session level (Eq.~\ref{eq:sparse-score}) without losing turn-level precision; the only price of a single imprint is the tie with the $\le M\varepsilon L$ units that contain the same rare token, which additional imprints resolve additively (App.~\ref{app:multi-imprint}). The dense margin shrinks as $L^{-1/2}$ because mean pooling divides the identifier's contribution among all $L$ tokens while the per-distractor noise stays at $d^{-1/2}$, so dense retrieval \emph{needs} short units. The model deliberately omits semantic structure and encoder anisotropy (App.~\ref{app:dense-tightness}), so its constants are not predictive; its content is the direction of the dependence on $L$, which \S\ref{sec:exp-granularity} confirms. It is stated for imprint versus dense scoring; the granularity dependence of BM25 is an empirical finding, discussed in App.~\ref{app:bm25}.


\section{Experiments}
\label{sec:experiments}


\textbf{Datasets.} We evaluate on two benchmarks: \textbf{LoCoMo}~\citep{maharana2024locomo} (27 sessions per conversation) and \textbf{LongMemEval}~\citep{wu2025longmemeval} (about 500 sessions per question), an 18$\times$ range in conversation length; \S\ref{sec:exp-scaling} additionally uses nested 50--350-session subsets of LongMemEval. Following LongMemEval, its 30 abstention questions are excluded from retrieval metrics.

\textbf{Baselines.} Memory systems evaluated under the unified setup of~\citet{xu2026memgas}, whose reported numbers we use: session-level Contriever~\citep{izacard2022contriever}, RecurSum~\citep{wang2025recursum}, MPC~\citep{lee2023mpc}, SeCom~\citep{pan2025secom}, and MemGAS~\citep{xu2026memgas}. HippoRAG\,2~\citep{gutierrez2024hipporag}, RAPTOR~\citep{sarthi2024raptor} and A-Mem~\citep{xu2026amem} are run by us with their official code under the same protocol (marked $^\dagger$; App.~\ref{app:official}); RAPTOR and A-Mem are reported on LoCoMo only because of their LLM cost at 500 sessions. Under IMPRINT's tokenizer, evaluation code and generation pipeline we also run session-level BM25~\citep{robertson2009bm25} (Table~\ref{tab:main}) and the turn-level retrievers of App.~\ref{app:granularity}.

\textbf{Metrics.} Retrieval: Recall@$k$ and NDCG@$k$ for $k\!\in\!\{3,5,10\}$. Generation: QA-F1 (F1), BLEU-4 (B-4), ROUGE-1 (R-1), ROUGE-L (R-L), BERTScore (BS).

\textbf{Implementation.} IMPRINT uses the Contriever tokenizer; the dense complement uses turn-level Contriever embeddings with $\alpha = 0.3$. Index construction needs no training and no LLM calls, only one frozen-encoder pass over each new turn (for the dense channel and the consolidation pool; App.~\ref{app:impl:compute}); retrieval scoring runs on CPU and needs no GPU at query time, and with $\alpha=0$ the ranking uses no vectors at all (72.2 R@3 on LoCoMo). Every method we run shares one generation pipeline: top-3 sessions, a filter and a generate stage with GPT-4o-mini, and identical prompts except that IMPRINT's filter prompt additionally exposes the consolidated memory units (App.~\ref{app:impl:prompts}). All hyperparameters ($\tau\!=\!0.75$, $\delta\!=\!0.5$, $\alpha\!=\!0.3$, floor $=\!1/2$) are fixed. Appendix~\ref{app:impl} has more detail.

\subsection{Main Results}
\label{sec:exp-main}

\looseness=-1 Table~\ref{tab:main} reports retrieval and generation. IMPRINT leads every baseline on every retrieval metric and, except for BLEU-4 on LongMemEval, on every generation metric: $+13.90$ / $+15.75$ Recall@3 and $+3.92$ / $+1.83$ QA-F1 over the strongest memory system (HippoRAG\,2 on LoCoMo, MemGAS on LongMemEval); every LoCoMo gain over MemGAS re-run under our pipeline is significant at $p<10^{-4}$ (paired bootstrap, 1{,}974 questions, App.~\ref{app:results:significance}). Against turn-level Contriever, the strongest training-free dense alternative (Table~\ref{tab:turn-dense}), the lead is $+21.9$ / $+1.9$ Recall@3 and $+5.1$ / $+0.15$ QA-F1; IMPRINT also exceeds turn-level BM25 and the BM25\,+\,Contriever hybrid that uses the same units and $\alpha$ ($+0.6$ / $+5.5$ Recall@3; App.~\ref{app:granularity}). Consolidated Memory Units contribute $+1.0$ QA-F1 on LoCoMo and $+0.2$ on LongMemEval, in line with how often turns merge (App.~\ref{app:impl:context}).

\subsection{The Granularity--Scoring Interaction}
\label{sec:exp-granularity}

\begin{figure}[h]
\vspace{-1.5ex}
\centering
\includegraphics[height=1.7in]{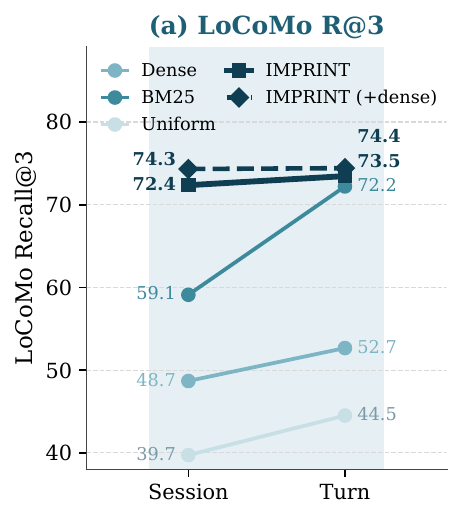}\hfill
\includegraphics[height=1.7in]{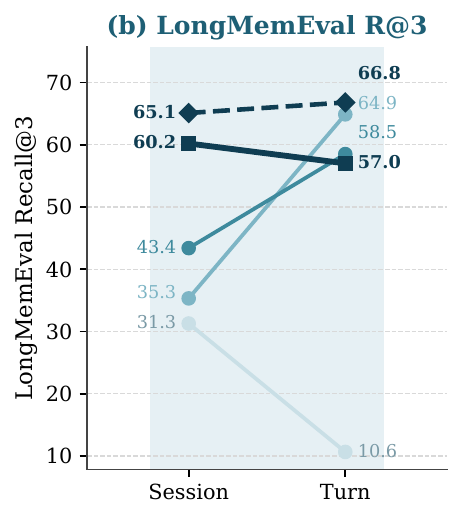}\hfill
\includegraphics[height=1.7in]{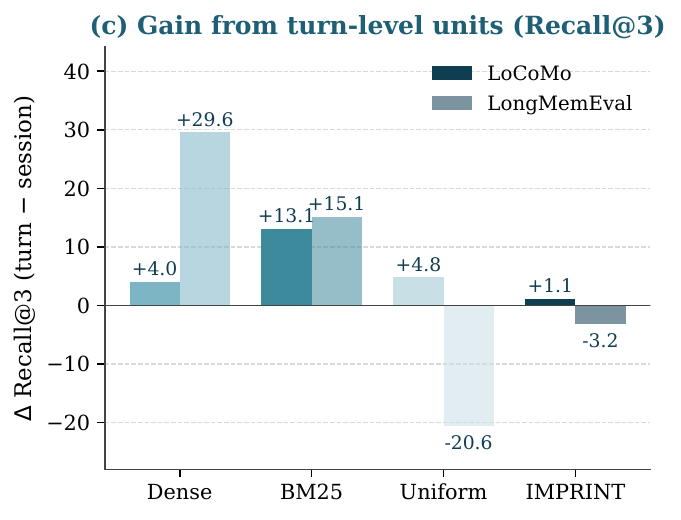}
\vspace{-2ex}
\caption{\textbf{Granularity$\,\times\,$scoring interaction.} (a,b)~Recall@3 at session vs.\ turn units. (c)~Gain from turn-level units: large for dense and BM25, negligible for imprint scoring (``+dense'': full system).}
\label{fig:granularity-concentration}
\vspace{-2.5ex}
\end{figure}

Figure~\ref{fig:granularity-concentration} crosses segmentation granularity (session vs.\ turn, turn scores max-pooled to their session) with the scoring rule (dense, BM25, uniform, IMPRINT) under the same tokenizer. Imprint weighting alone reaches 72.4 / 60.2 R@3 from a session-level index (the full system with $\alpha=0$ gives 72.2 on LoCoMo; the two implementations differ only in unit filtering and tokenization details) and moves by only $+1.1$ / $-3.2$ when the unit shrinks to a turn, whereas turn-level units gain dense scoring $+4.0$ / $+29.6$ and BM25 $+13.1$ / $+15.1$: dense scoring needs short units, as Theorem~\ref{thm:granularity-scoring} predicts, and empirically so does BM25 (App.~\ref{app:bm25}), whereas rarity weighting does not. Session-level BM25, the configuration tested by prior work, is therefore the one setting in which sparse retrieval fails. App.~\ref{app:granularity} compares IMPRINT with the strongest training-free dense configuration, turn-level Contriever (Table~\ref{tab:turn-dense}), and gives the full analysis.

\subsection{Ablations}
\label{sec:exp-ablation}

\begin{figure}[h]
\vspace{-2.5ex}
\centering
\includegraphics[height=1.42in]{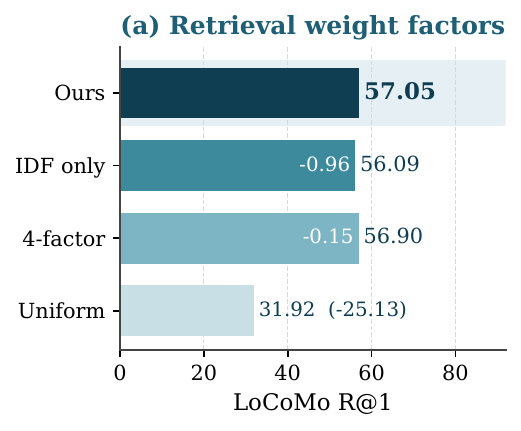}\hfill
\includegraphics[height=1.42in]{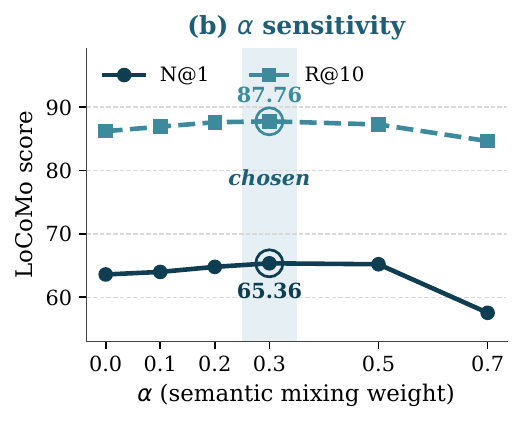}\hfill
\includegraphics[height=1.42in]{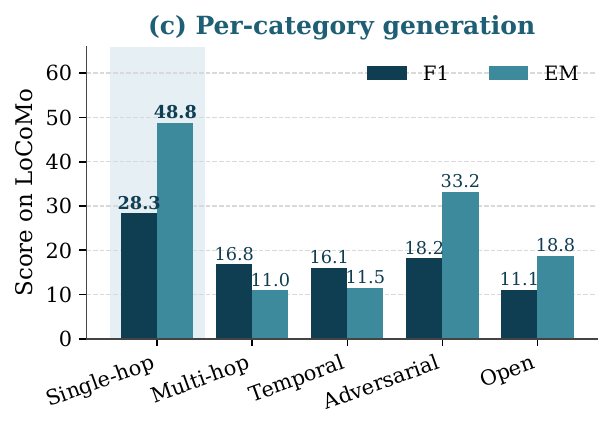}
\vspace{-3ex}
\caption{\textbf{Ablations.} (a)~Weight variants on LoCoMo R@1. (b)~$\alpha$ sensitivity on LoCoMo. (c)~Per-category generation on LoCoMo.}
\label{fig:ablation-triptych}
\vspace{-2.5ex}
\end{figure}

We isolate three design choices: the weight formula, the dense--sparse mixing $\alpha$, and per-category retrieval patterns. Figure~\ref{fig:ablation-triptych} reports all three.

\textbf{Weight factors.} Removing all weighting (uniform) collapses R@1 by $25.1$ ($57.05\to31.92$); removing only session specificity costs $1.0$; using the four-factor relational weight \emph{at retrieval} costs $0.2$, consistent with the two-vs-four split described in \S\ref{sec:method-pool}. The three rarity-weighted variants are within $0.1$ of each other on Recall@3, so the choice among them matters only for the top rank.

\textbf{Mixing coefficient.} Pure imprint-following ($\alpha\!=\!0$) already achieves R@3 $= 72.2$ on LoCoMo; the turn-level dense complement adds up to $2.3$ points with a broad optimum around our a-priori $\alpha = 0.3$, and dense-dominant mixing ($\alpha\!=\!0.7$) drops $6.5$ points.

\textbf{Per-category breakdown.} Single-hop QA-F1 reaches 28.33 (EM 48.75), the highest of any category, because rare-entity matching is the most direct fit. Adversarial reaches 33.18 EM, indicating that sharper retrieval helps abstention. Temporal questions reach 16.1 F1, while open-domain questions remain challenging because they require reasoning \emph{over} retrieved evidence beyond entity matching.

\subsection{Scaling with Conversation Length}
\label{sec:exp-scaling}

\begin{figure}[h]
  \centering
  \vspace{-3ex}
  \scalebox{0.95}{%
    \begin{minipage}{\textwidth}
      \centering
      \begin{subfigure}[b]{0.3\textwidth}\centering
        \includegraphics[width=\linewidth]{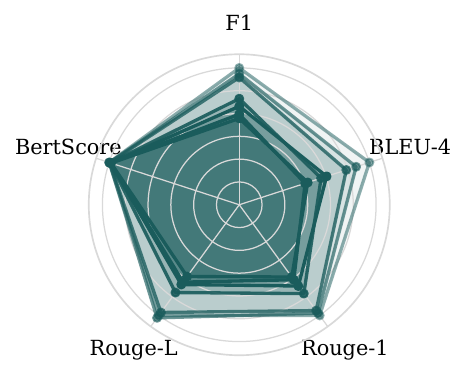}
        \caption{IMPRINT, 50$\to$500 sessions}\label{fig:radar-imprint}
      \end{subfigure}\hfill
      \begin{subfigure}[b]{0.3\textwidth}\centering
        \includegraphics[width=\linewidth]{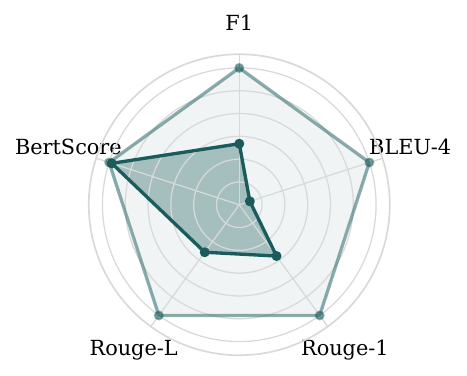}
        \caption{MemGAS, 50$\to$500 sessions}\label{fig:radar-memgas}
      \end{subfigure}\hfill
      \begin{subfigure}[b]{0.3\textwidth}\centering
        \includegraphics[width=0.84\linewidth]{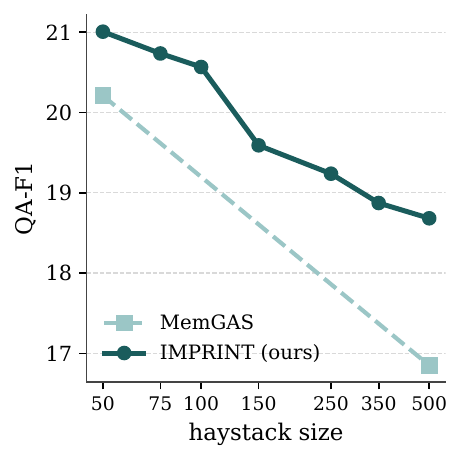}
        \caption{QA-F1 vs.\ haystack size}\label{fig:line-f1}
      \end{subfigure}
      \begin{subfigure}[b]{0.3\textwidth}\centering
        \includegraphics[width=0.84\linewidth]{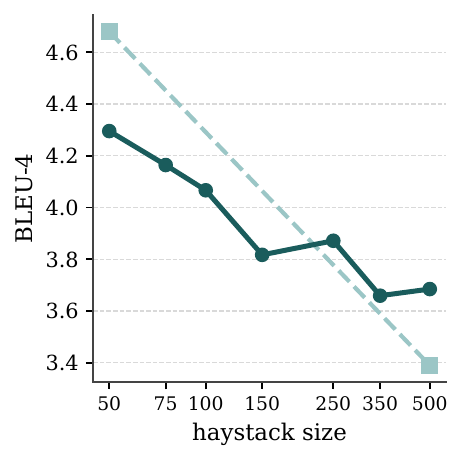}
        \caption{BLEU-4 vs.\ haystack size}\label{fig:line-bleu4}
      \end{subfigure}\hfill
      \begin{subfigure}[b]{0.3\textwidth}\centering
        \includegraphics[width=0.84\linewidth]{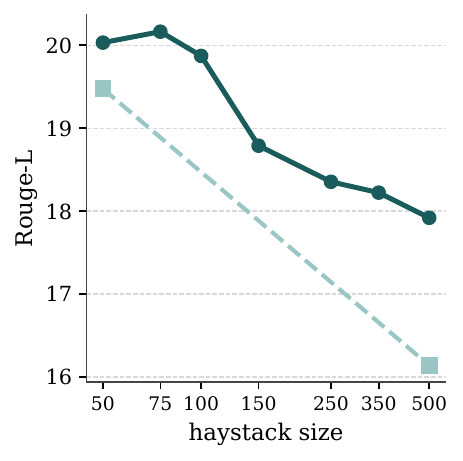}
        \caption{ROUGE-L vs.\ haystack size}\label{fig:line-rougel}
      \end{subfigure}\hfill
      \begin{subfigure}[b]{0.3\textwidth}\centering
        \includegraphics[width=0.84\linewidth]{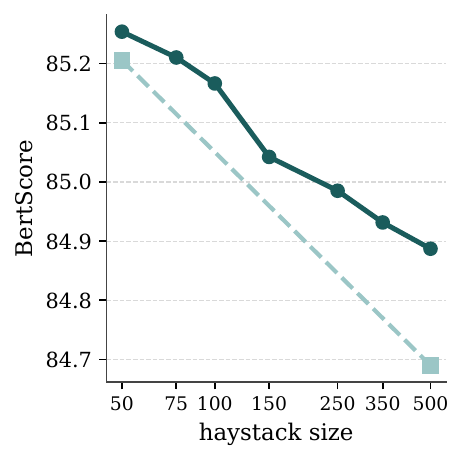}
        \caption{BERTScore vs.\ haystack size}\label{fig:line-bertscore}
      \end{subfigure}
    \end{minipage}%
  }
  \caption{\textbf{Scaling 50--500 sessions.} (a,b)~Radar plots, 50$\to$500 sessions. (c--f)~Per-metric trajectories.}
  \label{fig:long-session-maintenance}
  \vspace{-4ex}
\end{figure}

We test nested LongMemEval subsets at $50, 75, 100, 150, 250, 350, 500$ sessions (Figure~\ref{fig:long-session-maintenance}). (i)~Every retriever we run loses $18$--$21$ Recall@3 from 50 to 500 sessions (IMPRINT $85.1\to66.8$, turn-level Contriever $85.1\to64.9$, BM25 $76.6\to58.5$) with a stable ordering, so the loss is a property of the haystack. (ii)~IMPRINT's lead over MemGAS is $+4.7$ Recall@3 at 50 sessions and $+15.8$ at 500, and its QA-F1 falls by $2.3$ ($21.0\to18.7$) against MemGAS's $3.4$ ($20.2\to16.9$; MemGAS's 50-session point is our re-run on LongMemEval's 50-session variant, its 500-session values are those reported by \citet{xu2026memgas}). (iii)~At 500 sessions HippoRAG\,2 needs two LLM calls for each of 51{,}694 unique sessions, RAPTOR about $10^{3}$ summaries and A-Mem about $5\times10^{3}$ sequential LLM calls per haystack (App.~\ref{app:official}); IMPRINT's table of token counts is extended, never rebuilt.

\section{Conclusion and Limitations}
\label{sec:conclusion}
\looseness=-1 The bottleneck of long-term agent memory is the retrieval primitive, not the memory structure: we reframe recall as \emph{imprint-following}, where rare user-specific tokens, rather than dense embeddings, carry the retrieval signal, and instantiate it in IMPRINT, whose single Token Profile Table serves as both an IDF-modulated inverted index and the driver of an online consolidation pool. Across LoCoMo and LongMemEval, IMPRINT improves over the strongest prior memory system by up to +15.75 Recall@3 and +3.92 QA-F1 while requiring no training, no LLM calls at indexing and no GPU at retrieval time, and it also outperforms BM25 and BM25--dense hybrids under an identical pipeline.


\looseness=-1 Three limitations point to next steps: retrievers trained for retrieval (SPLADE, ColBERTv2) may keep a recall edge that a training-free index cannot fully close; imprint-following helps least on temporal and open-domain questions, whose bottleneck is reasoning \emph{over} the evidence; and the token statistics depend on a fixed English subword tokenizer, so adaptive or multilingual tokenization is future work.

\section*{AI use statement}
In this work, we used generative AI tools to formulate mathematical claims, provide ingredients for proving them, and implement methods.
We also used them to polish the paper for readability.
We have reviewed all AI-assisted work and take responsibility for the final content of this work, including any text, claims or artifacts produced with the aid of generative AI.

\section*{Reproducibility Statement}
The retrieval side of IMPRINT is deterministic and requires no training. Appendix~\ref{app:impl} lists every hyperparameter (Table~\ref{tab:hyperparams}), the complete construction and consolidation algorithms (Algorithms~\ref{alg:tpt} and~\ref{alg:consolidate}), the exact prompts of the two-stage generator, and the evaluation protocol; Appendix~\ref{app:datasets} documents dataset processing and statistics. All numbers in the main tables are produced by two scripts (\texttt{retrieval.py} and \texttt{generation.py}) contained in the supplementary code, together with the baseline runner used for the sparse and late-interaction comparisons.

\section*{Ethics Statement}
This work uses only publicly available benchmarks (LoCoMo and LongMemEval) and introduces no new human-subject data. Because IMPRINT stores rare user-specific identifiers verbatim, a deployed Token Profile Table is personally identifying data; Appendix~\ref{app:broader-impacts} discusses privacy risks and deployment-time mitigations (data minimization, user-controlled deletion, and audit logging).

\bibliographystyle{iclr2027_conference}
\bibliography{ref}

\newpage
\appendix
\section{Extended Theoretical Discussion}
\label{app:theory}

This appendix gives the full proof of Theorem~\ref{thm:granularity-scoring} (\S\ref{app:proof}--\ref{app:dense-norm}), extends it to multi-imprint queries (\S\ref{app:multi-imprint}), spells out the role of session specificity (\S\ref{app:sessspec}), and discusses the tokenizer (\S\ref{app:tokenization}), the scope of the dense model (\S\ref{app:dense-tightness}), BM25 (\S\ref{app:bm25}) and the consolidation weight (\S\ref{app:consolidation-theory}).

\subsection{Proof of Theorem~\ref{thm:granularity-scoring}}
\label{app:proof}

\begin{proof}[Proof of Theorem~\ref{thm:granularity-scoring}]
\emph{(a) Imprint.} Restricting Eq.~\eqref{eq:sparse-score} to $t^{\star}$ gives $s_{\textsc{Imp}}(q,u)=w(t^{\star})\log(1+\mathrm{tf}(t^{\star},u))$ with $w(t^{\star})=\mathrm{IDF}(t^{\star})\rho(t^{\star})$ computed on the realized memory; $\mathrm{IDF}(t^{\star})=\log\frac{N+1}{\mathrm{df}(t^{\star})+1}>0$ as soon as $\mathrm{df}(t^{\star})<N$, and $\rho(t^{\star})\ge\tfrac12$, so $w(t^{\star})>0$. The target contains the planted copy, hence $\mathrm{tf}(t^{\star},u^{+})\ge1$ and $s_{\textsc{Imp}}(q,u^{+})\ge w(t^{\star})\log 2$; a distractor without $t^{\star}$ has $\mathrm{tf}=0$ and scores exactly $0$. This proves Eq.~\eqref{eq:thm-imp} deterministically, for every $L$. A distractor contains $t^{\star}$ in a given slot with probability $\varepsilon$, so by a union bound over its $L$ slots it contains $t^{\star}$ with probability at most $\varepsilon L$, and the expected number of such distractors among $M$ candidates is at most $M\varepsilon L$. Only these can tie with or outrank the target: chance copies raise a distractor to $w(t^{\star})\log(1+\mathrm{tf})$, while the target scores $w(t^{\star})\log(2+X)$ with $X$ its own number of chance copies, and neither quantity depends on the $L-1$ (respectively $L$) non-matching slots. No limit in $N$ is required.

\emph{(b) Dense.} Write $\phi(u)=\frac1L\sum_{i}h_i$. In $u^{+}$ the planted slot contributes $\langle h^{\star},h^{\star}\rangle/L=1/L$ to the numerator and each other slot contributes $\langle h^{\star},h_i\rangle/L$, which has mean $0$ and variance $1/(dL^{2})$ by isotropy; in $u^{-}$ all $L$ slots are of the latter kind. Hence $\mathbb{E}\langle h^{\star},\phi(u^{+})\rangle-\mathbb{E}\langle h^{\star},\phi(u^{-})\rangle=1/L$ exactly. Because the slot vectors are independent and isotropic, $\mathbb{E}\lVert\phi(u)\rVert^{2}=\frac{1}{L^{2}}\sum_{i}\lVert h_i\rVert^{2}=1/L$ for both unit types (the planted vector $h^{\star}$ is independent of the other slots), and \S\ref{app:dense-norm} shows $\lVert\phi(u)\rVert=L^{-1/2}\bigl(1+O(d^{-1/2})\bigr)$ with probability $1-e^{-\Omega(d)}$. Dividing the numerator gap by this norm gives the first part of Eq.~\eqref{eq:thm-dense}. For the noise, $\langle h^{\star},\phi(u^{-})\rangle$ is a mean of $L$ independent terms of variance $1/d$, so its standard deviation is $(Ld)^{-1/2}$, which becomes $\Theta(d^{-1/2})$ after division by $\lVert\phi(u^{-})\rVert=\Theta(L^{-1/2})$. The margin-to-noise ratio is therefore $\Theta(L^{-1/2}/d^{-1/2})=\Theta(\sqrt{d/L})$.
\end{proof}

\subsection{Norm Concentration for Mean-Pooled Units}
\label{app:dense-norm}

Let $\bar h=\tfrac{1}{L}\sum_{i=1}^{L}h_i$ with $h_i$ independent and uniform on $\mathbb{S}^{d-1}$ (one slot may instead be the fixed unit vector $h^{\star}$, which changes nothing below). Then
\[
    \mathbb{E}\lVert\bar h\rVert^{2}=\tfrac{1}{L^{2}}\Bigl(\sum_{i=1}^{L}\lVert h_i\rVert^{2}+2\sum_{i<j}\mathbb{E}\langle h_i,h_j\rangle\Bigr)=\tfrac{1}{L^{2}}\cdot L=\tfrac{1}{L},
\]
because the cross terms vanish by isotropy and independence. For concentration, each $\langle h_i,h_j\rangle$ ($i\neq j$) is sub-Gaussian with variance proxy $1/d$ by L\'evy's lemma and the map $(h_1,\ldots,h_L)\mapsto\lVert\bar h\rVert$ is $L^{-1}$-Lipschitz in each argument, hence $\bigl|\lVert\bar h\rVert-L^{-1/2}\bigr|=O(d^{-1/2})$ with probability $1-e^{-\Omega(d)}$. The bag-of-random-vectors model assigns independent vectors to slots even when two slots carry the same token; with a fixed embedding per token type, repeated tokens add non-negative cross terms, which \emph{increase} $\lVert\bar h\rVert$ and therefore only shrink the dense margin further, so Eq.~\eqref{eq:thm-dense} is an upper bound on the dense margin in that case.

\subsection{Multi-Imprint Queries}
\label{app:multi-imprint}

The main theorem treats a single imprint. Practical queries (e.g., \emph{``dentist appointment three weeks ago''}) carry several. Let $q$ contain $m$ imprints $t^{\star}_1,\ldots,t^{\star}_m$ with masses $\varepsilon_j$, all planted in $u^{+}$, and assume no chance repetitions, i.e.\ $\mathrm{tf}(t^{\star}_j,u)\le1$ for every imprint and unit (the event that a unit repeats an imprint has probability $O(\varepsilon_j^{2}L^{2})$).

\begin{corollary}[Additive composition]
\label{cor:composition}
For every distractor that contains none of the imprints, $s_{\textsc{Imp}}(q,u^{+})-s_{\textsc{Imp}}(q,u^{-})\ge\log 2\sum_{j=1}^{m}w(t^{\star}_j)$, independently of $L$, and a distractor can tie with the target only if it contains every imprint, an event of probability at most $\prod_{j}\varepsilon_jL$. Under the dense model with $d\gg m$, the expected margin is $\Theta(\sqrt{m/L})$ while the per-distractor noise stays $\Theta(d^{-1/2})$.
\end{corollary}

\begin{proof}
$s_{\textsc{Imp}}$ is a sum of per-token contributions, so the bound of Theorem~\ref{thm:granularity-scoring}(a) applies to each imprint and adds up; with $\mathrm{tf}\le1$ every imprint contributes either $0$ or $w(t^{\star}_j)\log 2$, so a distractor that misses one imprint trails the target by $w(t^{\star}_j)\log 2$ on that token and can match it nowhere else. For the dense rule, the query embedding is $\phi(q)=\tfrac{1}{m}\sum_j h^{\star}_j$ with $\lVert\phi(q)\rVert=\Theta(m^{-1/2})$ under near-orthogonality ($d\gg m$); the normalized query has $m$ matching contributions of size $\Theta(1/(\sqrt{m}L))$ in $\langle\cdot,\phi(u^{+})\rangle$, and dividing by $\lVert\phi(u^{+})\rVert=\Theta(L^{-1/2})$ gives $\Theta(\sqrt{m/L})$; the noise computation is unchanged.
\end{proof}

Additional imprints therefore both enlarge the sparse margin additively and shrink the set of units that can tie with the target multiplicatively, whereas they help the dense rule only as $\sqrt m$ and do not remove its $L^{-1/2}$ decay.

\subsection{Effect of Session Specificity}
\label{app:sessspec}

The bound keeps $\rho(t^{\star})\in[\tfrac12,1]$ as a factor. Substituting the explicit form sharpens it: if $t^{\star}$ appears in $k$ of $N$ sessions, $\rho(t^{\star})=\tfrac12+\tfrac12\bigl(1-H_b(k/N)/\log 2\bigr)$, so $\rho\to 1$ as $k/N\to 0$ (the personal-memory regime, where each rare token marks one episode) and $\rho=\tfrac12$ at the maximum-entropy point $k/N=\tfrac12$. The two factors of $w(t)$ thus reinforce each other precisely for session-concentrated imprints, while a token spread over half of the sessions is down-weighted by a factor of $2$ on top of its already small IDF; a token present in every session has $\mathrm{IDF}=0$ and drops out of the score altogether.

\subsection{Role of the Tokenizer}
\label{app:tokenization}

The analysis is stated for whatever token inventory the tokenizer produces: an imprint is a \emph{token} that is rare in the memory. Changing the tokenizer changes which strings are imprints. A rare word that one tokenizer keeps whole may be split by another into common subwords (``Zanzibar'' $\to$ ``Zan''+``zi''+``bar''), in which case its imprint disappears and only the co-occurrence of the pieces, captured by the multi-token score, remains; conversely a tokenizer with a larger vocabulary creates more imprints. We make no robustness claim across tokenizers. All results use the Contriever WordPiece tokenizer, which is also the tokenizer of the dense channel, so both channels see the same units.

\subsection{Scope of the Dense Model}
\label{app:dense-tightness}

The bag-of-random-vectors model isolates one mechanism, dilution by mean pooling, and deliberately omits two properties of real encoders. First, it has no semantic structure: distinct tokens are near-orthogonal, so the model cannot describe how an encoder places a rare identifier next to topically similar distractors; this is why the model's constants are not predictive and why, on LoCoMo, turn-level dense scoring still trails imprint scoring by $22$ Recall@3 although turns are short (App.~\ref{app:granularity}). Second, BERT-style encoders are anisotropic: token states share a large common component, so $\lVert\phi(u)\rVert$ does not shrink as $L^{-1/2}$ and the per-distractor noise is not $d^{-1/2}$. The argument survives after removing the common component (mean-centering, as is standard practice), because it is the centered residual that carries the identifier; the qualitative content, that the identifier's share of the pooled vector decays as $1/L$ while the distractor noise does not, is what \S\ref{sec:exp-granularity} tests, and the numbers there (dense $+4.0$ / $+29.6$ R@3 from turn-level units, imprint $+1.1$ / $-3.2$) agree with the direction, not with any constant. Eq.~\eqref{eq:thm-dense} is stated for mean pooling, the standard for session encoding in MemoryBank, A-Mem, and MemGAS. Max or attention pooling can in principle preserve a $\Theta(1)$ signal independent of $L$, but at the cost of either losing multi-topic capacity in a single vector or requiring per-query attention over the full session, which raises retrieval cost from $O(1)$ to $O(L)$ per session.

\subsection{Empirical Note on BM25}
\label{app:bm25}

Theorem~\ref{thm:granularity-scoring} compares imprint scoring with dense scoring; it makes no statement about BM25 or TF--IDF, and for a single-imprint query a BM25 score is also length-robust up to its length normalization. The strong granularity dependence of BM25 that we observe (Fig.~\ref{fig:granularity-concentration}: $+13.1$ and $+15.1$ R@3 from turn-level units) is therefore an empirical finding. Two of its ingredients can be named. Under BM25 the contribution of the rare match is multiplied by the length-normalization factor $(k_1+1)/(1+k_1(1-b+bL/\overline{L}))$, so a target session longer than average is penalized on exactly the token that identifies it, and the term-frequency factor of common query tokens saturates at $k_1+1$, so a session that happens to contain several of them collects a score comparable to one rare match. Under IMPRINT there is no length normalization, the rare match contributes $w(t^{\star})\log(1+\mathrm{tf})$ regardless of $L$, and a token present in every session receives weight $0$ under Eq.~\eqref{eq:idf}. The uniform scorer in Fig.~\ref{fig:granularity-concentration} (all weights equal) is the extreme case in which common tokens dominate, and it benefits most from fine granularity while remaining far below every rarity-weighted rule. Which of these ingredients dominates on a given corpus we do not claim to know; the evidence for the ordering of the scorers is the experiment.

\subsection{Connection to the Consolidation Weight}
\label{app:consolidation-theory}

Theorem~\ref{thm:granularity-scoring} concerns the retrieval weight $w(t)$. The consolidation weight $w_{\text{cons}}(t)=w(t)(1+\beta_c c(t))(1+\beta_r r(t))$ of Eq.~\eqref{eq:weight-consolidation} is used only to decide which tokens survive a merge (Algorithm~\ref{alg:consolidate}) and never enters retrieval scoring. Because the two bonuses are bounded, $w_{\text{cons}}(t)\in[w(t),\,(1+\beta_c)(1+\beta_r)\,w(t)]=[w(t),\,1.56\,w(t)]$ for $\beta_c=0.3$, $\beta_r=0.2$, a common token can only displace a rare token from a merged unit if their retrieval weights are already within a factor $1.56$ of each other. Retention therefore preserves, up to this constant, the tokens with the largest imprint margin, and among tokens of comparable rarity it prefers those the user has returned to ($\kappa(t)>0$) and those that connect diverse contexts.

%
%

\definecolor{IMPblue}   {RGB}{24,  95,165}
\definecolor{IMPbluelt} {RGB}{230,241,251}
\definecolor{IMPteal}   {RGB}{15, 110, 86}
\definecolor{IMPtealt}  {RGB}{225,245,238}
\definecolor{IMPamber}  {RGB}{186,117, 23}
\definecolor{IMPamberlt}{RGB}{250,238,218}
\definecolor{IMPgray}   {RGB}{ 95, 94, 90}
\definecolor{IMPgraylt} {RGB}{241,239,232}
\definecolor{IMPrule}   {RGB}{180,178,170}
\definecolor{IMPdark}   {RGB}{ 44, 44, 42}

\tcbset{
  impbox/.style={
    enhanced, breakable,
    colback=#1!8!white, colframe=#1!60!white,
    boxrule=0.6pt, arc=4pt,
    left=8pt, right=8pt, top=6pt, bottom=6pt,
    fonttitle=\bfseries\small\color{#1!60!black},
    attach boxed title to top left={yshift=-2mm, xshift=6mm},
    boxed title style={colback=#1!15!white, colframe=#1!60!white,
                        arc=3pt, boxrule=0.5pt}
  },
  notebox/.style={
    impbox=IMPamber,
    title={\faInfoCircle\quad Note}
  },
  pseudobox/.style={
    enhanced, breakable,
    colback=IMPgraylt, colframe=IMPrule,
    boxrule=0.5pt, arc=4pt,
    left=4pt, right=4pt, top=4pt, bottom=4pt,
  }
}

\lstdefinestyle{impcode}{
  basicstyle=\ttfamily\footnotesize\color{IMPdark},
  keywordstyle=\bfseries\color{IMPblue},
  commentstyle=\itshape\color{IMPgray},
  stringstyle=\color{IMPteal},
  backgroundcolor=\color{IMPgraylt},
  frame=none, xleftmargin=4pt, xrightmargin=4pt,
  breaklines=true, breakatwhitespace=true,
  columns=flexible, keepspaces=true,
}

\newcommand{\imprule}{{\color{IMPrule}\noindent\rule{\linewidth}{0.4pt}}}

\section{Implementation Details}
\label{app:impl}

{\color{IMPgray}\small
This appendix provides complete implementation details for reproducibility.
All hyperparameters are fixed across datasets unless stated otherwise.
Section references point to the main paper; the released code base is
$\sim$1{,}500 lines of Python.}

\imprule

\subsection{Hyperparameter Settings}
\label{app:impl:hyperparams}

Table~\ref{tab:hyperparams} lists every tunable quantity in IMPRINT.
All values are held fixed across LoCoMo and LongMemEval (and all of its nested subsets).

\begin{table}[h]
\centering
\caption{%
  \textbf{Complete hyperparameter table.}
  Colours indicate the component each parameter belongs to.
  All values are fixed; no dataset-specific tuning was performed.}
\label{tab:hyperparams}
\setlength{\tabcolsep}{7pt}
\renewcommand{\arraystretch}{1.25}
\small
\begin{tabular}{@{}l l c >{\raggedright\arraybackslash}p{0.40\linewidth}@{}}
\toprule
\rowcolor{IMPdark}
\textcolor{white}{\textbf{Component}} &
\textcolor{white}{\textbf{Parameter}} &
\textcolor{white}{\textbf{Value}} &
\textcolor{white}{\textbf{Description}} \\
\midrule
\rowcolor{IMPbluelt}
\multirow{5}{*}{\textcolor{IMPblue}{\textbf{Retrieval}}}
  & Mixing coefficient $\alpha$          & $0.3$   & Dense weight in Eq.\,\eqref{eq:combine}; $\alpha{=}0$ gives sparse-only \\
\rowcolor{IMPbluelt}
  & Affine floor                          & $0.5$   & $\rho(t) = \tfrac{1+\mathrm{SessSpec}(t)}{2}$; see Eq.\,\eqref{eq:weight-retrieval} \\
\rowcolor{IMPbluelt}
  & Max query tokens                      & $128$   & Tokenizer truncation for query encoding \\
\rowcolor{IMPbluelt}
  & Max unit tokens                       & $128$   & Tokenizer truncation per memory unit \\
\rowcolor{IMPbluelt}
  & Dense channel unit                    & turn    & Turn embeddings max-pooled per session (Eq.\,\ref{eq:combine}) \\
\midrule
\rowcolor{IMPtealt}
\multirow{6}{*}{\textcolor{IMPteal}{\textbf{Consolidation}}}
  & Merge threshold $\tau$                & $0.75$  & Cosine similarity gate in Eq.\,\eqref{eq:merge} \\
\rowcolor{IMPtealt}
  & Depth increment $\delta$              & $0.5$   & Additive depth growth per merge \\
\rowcolor{IMPtealt}
  & Token capacity $K_{\max}$             & $120$   & Max tokens retained per pool unit after pruning \\
\rowcolor{IMPtealt}
  & Consol.\ dampening $\beta_c$          & $0.3$   & Coefficient on $c(t)$ in $w_c(t)$ (Eq.\,\eqref{eq:weight-consolidation}) \\
\rowcolor{IMPtealt}
  & Co-occ.\ dampening $\beta_r$          & $0.2$   & Coefficient on $r(t)$ in $w_c(t)$ (Eq.\,\eqref{eq:weight-consolidation}) \\
\rowcolor{IMPtealt}
  & Co-occ.\ saturation $C_{\max}$        & $20$    & Denominator in $r(t) = \min(|\mathcal{N}(t)|/C_{\max},\,1)$ \\
\midrule
\rowcolor{IMPamberlt}
\multirow{5}{*}{\textcolor{IMPamber}{\textbf{Generation}}}
  & Top-$k$ sessions                      & $3$     & Sessions passed to filter+generate pipeline \\
\rowcolor{IMPamberlt}
  & Min.\ surfaced depth                  & $1.0$   & Only consolidated entries ($d_e\ge 1$, i.e.\ $\ge 2$ merges) become Memory Units \\
\rowcolor{IMPamberlt}
  & Max pool texts (filter) $U_{\max}$   & $60$    & Depth-sorted, de-duplicated pool texts fed to the filter stage \\
\rowcolor{IMPamberlt}
  & Max pool units per session            & $5$     & Deepest pool units logged per retrieved session \\
\rowcolor{IMPamberlt}
  & Generator max tokens                  & $4{,}000$ & LLM generation budget (both stages) \\
\midrule
\rowcolor{IMPgraylt}
\multirow{3}{*}{\textcolor{IMPgray}{\textbf{Encoder}}}
  & Dense backbone                        & Contriever & \texttt{facebook/contriever} \\
\rowcolor{IMPgraylt}
  & Embedding dimension $d$               & $768$   & Hidden state dimension \\
\rowcolor{IMPgraylt}
  & Embedding batch size                  & $64$    & Texts per forward pass \\
\bottomrule
\end{tabular}
\end{table}

\begin{tcolorbox}[notebox]
The four primary parameters $\{\alpha, \tau, \delta, \text{floor}\}$ are
the only quantities that need attention before running IMPRINT. All are
fixed at the values above. The remaining knobs (consolidation dampening,
co-occurrence saturation, generation budgets) act on auxiliary parts of
the pipeline and were not tuned per dataset; sensitivity analyses for
$\alpha$ and the affine floor are reported in
\S\ref{app:impl:sensitivity}.
\end{tcolorbox}

\subsection{Token Profile Table Construction}
\label{app:impl:tpt}

\imprule

The Token Profile Table $\mathcal{P}$ is built in a single left-to-right pass
over the session stream. Algorithm~\ref{alg:tpt} gives the complete procedure.

\begin{algorithm}[h]
\caption{Incremental Token Profile Table Construction}
\label{alg:tpt}
\begin{algorithmic}[1]
\Require Sessions $\{S_1,\ldots,S_N\}$; tokenizer $\mathcal{T}$;
         dense encoder $\phi$ with hidden states $h(\cdot)$
\Ensure  Profile $\mathcal{P}$; consolidated pool $\mathcal{C}$
\State Initialise $\mathcal{P}$:
       $\mathrm{freq} \leftarrow \mathbf{0}$,
       $\mathrm{sess} \leftarrow \emptyset$,
       $\kappa \leftarrow \mathbf{0}$,
       $\mathcal{N} \leftarrow \emptyset$,
       $\mathcal{C} \leftarrow \emptyset$
\For{$i = 1 \to N$}
  \For{each turn $u \in S_i$}
    \State $\{t_1,\ldots,t_\ell\} \leftarrow \mathcal{T}(u)$
           \Comment{Subword tokenisation, strip special tokens}
    \State $h_1,\ldots,h_\ell \leftarrow \phi(u)$
           \Comment{Token-level hidden states, \S\ref{app:impl:encoder}}
    \For{$t \in \{t_1,\ldots,t_\ell\}$}
      \State $\mathrm{freq}[t] \mathrel{+}= 1$
      \State $\mathrm{sess}[t] \mathrel{\cup}= \{i\}$
      \State $\mathcal{N}[t] \mathrel{\cup}= \{t_1,\ldots,t_\ell\} \setminus \{t\}$
    \EndFor
    \State $e_{\text{new}} \leftarrow \textsc{MakeUnit}(u,\{t_j\},\{h_j\}, i)$
    \State $\mathcal{C} \leftarrow \textsc{Consolidate}(\mathcal{C}, e_{\text{new}}, \mathcal{P})$
           \Comment{Algorithm~\ref{alg:consolidate}}
  \EndFor
  \State $\mathcal{P}{.}n\_\mathrm{sessions} \leftarrow i$
  \State \textsc{RecomputeEmbeddings}$(\mathcal{C}, \mathcal{P})$
         \Comment{Refresh IDF-weighted pool embeddings after each session}
\EndFor
\end{algorithmic}
\end{algorithm}

\paragraph{Complexity.}
Each turn insertion costs $O(|\mathcal{T}(u)|)$ for profile updates and
$O(|\mathcal{C}|)$ for the nearest-neighbour lookup in the pool.
Total construction time is $O\!\left(\sum_{i,j}|\mathcal{T}(u_j^{(i)})| + M \cdot |\mathcal{C}|\right)$,
where $M$ is the total number of turns.
The profile itself occupies $O(|\mathcal{V}| \cdot N)$ memory;
in practice $|\mathcal{V}| \ll 30{,}000$ for a single conversation.

\subsection{Consolidation Pool Algorithm}
\label{app:impl:algo}

\imprule

\begin{algorithm}[h]
\caption{Online Pool Consolidation}
\label{alg:consolidate}
\begin{algorithmic}[1]
\Require New unit $e_{\text{new}}$; pool $\mathcal{C}$; profile $\mathcal{P}$;
         threshold $\tau$; capacity $K_{\max}$; depth increment $\delta$;
         dampening coefficients $\beta_c,\beta_r$
\Ensure  Updated pool $\mathcal{C}$; updated $\mathcal{P}.\kappa$
\If{$|\mathcal{C}| = 0$}
  \State $\mathcal{C} \leftarrow \{e_{\text{new}}\}$; \Return
\EndIf
\State $e^\star \leftarrow \arg\max_{e \in \mathcal{C}}\,\cos\!\bigl(\phi(e_{\text{new}}),\,\phi(e)\bigr)$
\If{$\cos\!\bigl(\phi(e_{\text{new}}),\,\phi(e^\star)\bigr) > \tau$}
  \State $T_{\text{merged}} \leftarrow T_{e^\star} \cup T_{e_{\text{new}}}$
  \If{$|T_{\text{merged}}| > K_{\max}$}
    \State $w_c(t) \leftarrow w(t)\cdot\bigl(1+\beta_c\,c(t)\bigr)\cdot\bigl(1+\beta_r\,r(t)\bigr)$
           \hfill\Comment{4-factor consolidation weight, Eq.\,\eqref{eq:weight-consolidation}}
    \State $T_{\text{merged}} \leftarrow \operatorname{top-}K_{\max}\!\bigl(\{(t, w_c(t))\}_{t\in T_{\text{merged}}}\bigr)$
  \EndIf
  \For{$t \in T_{e^\star} \cup T_{e_{\text{new}}}$}
    \State $\kappa[t] \mathrel{+}= 1$
  \EndFor
  \State $e^\star.T \leftarrow T_{\text{merged}}$;
         $e^\star.R \leftarrow e^\star.R \,\|\, e_{\text{new}}.R$
  \State $e^\star.d \leftarrow e^\star.d + \delta$;
         $e^\star.n\_\mathrm{cons} \mathrel{+}= 1$
  \State $e^\star.\mathrm{sessions} \mathrel{\cup}= e_{\text{new}}.\mathrm{sessions}$
  \State \textsc{RecomputeEmbedding}$(e^\star, \mathcal{P})$
\Else
  \State $\mathcal{C} \leftarrow \mathcal{C} \cup \{e_{\text{new}}\}$
\EndIf
\end{algorithmic}
\end{algorithm}

\paragraph{Auxiliary factors.}
The consolidation count $c(t)$ and co-occurrence richness $r(t)$ are
defined as
\begin{equation}
  c(t) \;=\; \frac{\kappa[t]}{1 + \kappa[t]}\,, \qquad
  r(t) \;=\; \min\!\bigl(\,|\mathcal{N}(t)|/C_{\max},\ 1\bigr)\,,
\end{equation}
where $\kappa[t]$ is the number of merges in which $t$ has participated,
$\mathcal{N}(t)$ is the set of tokens that have ever co-occurred with $t$
inside a unit, and $C_{\max}=20$ is a fixed saturation point.
Both $c(t)$ and $r(t)$ lie in $[0,1]$.

\paragraph{Dampening coefficients.}
The dampening coefficients $\beta_c=0.3$ and $\beta_r=0.2$ keep the
multiplicative bonuses close to unity, so that the auxiliary factors
shape token retention but do not dominate the IDF-driven base weight.
Using the four-factor weight at retrieval time instead of the 2-factor
weight costs $0.2$ R@1 (Fig.~\ref{fig:ablation-triptych}a), so keeping the
bonuses small and confining them to token retention is the conservative choice.

\paragraph{Retrieval vs.\ consolidation weight.}
Algorithm~\ref{alg:consolidate} uses $w_c(t)$ \emph{only} to decide
which tokens to retain inside a merged unit. The retrieval scoring at
query time uses the strictly simpler 2-factor weight
$w(t) = \mathrm{IDF}(t)\cdot\rho(t)$ from Eq.\,\eqref{eq:weight-retrieval}; this separation is
empirically validated by the weight-factor ablation in the main text.

\paragraph{IDF-weighted embedding.}
After each merge or session boundary, pool embeddings are recomputed as:
\begin{equation}
  \phi(e) = \frac{\displaystyle\sum_{t \in T_e} \mathrm{IDF}(t)\cdot h(t)}
                 {\displaystyle\sum_{t \in T_e} \mathrm{IDF}(t)},
\end{equation}
where $h(t)$ is the dense encoder's last hidden state for token $t$,
extracted once at unit-creation time and cached. Recomputation uses
updated IDF statistics after each session so that pool geometry remains
aligned with the evolving profile.

\subsection{Encoder Details}
\label{app:impl:encoder}

\imprule

\paragraph{Token hidden states.}
Per-token hidden states $h(t)$ are obtained by a single forward pass
through Contriever.
Special tokens (\texttt{[CLS]}, \texttt{[SEP]}, \texttt{[PAD]}) are stripped
before indexing into the hidden-state matrix; only content tokens contribute
to pool embeddings and IDF-weighted unit embeddings.

\paragraph{Turn embeddings.}
For the optional dense channel, every turn unit is embedded once at indexing
time by mean-pooling its non-special token hidden states with attention-mask
weighting (128-token truncation) followed by $\ell_2$ normalisation (standard
Contriever inference), in batches of 64. A session's dense score is the maximum
cosine over its turns.

\paragraph{Alternative encoders.}
The codebase exposes Contriever via the alias \texttt{contriever} and accepts any
other HuggingFace encoder path through the \texttt{--retriever} flag; every result
in this paper uses Contriever.

\subsection{Retrieval Scoring Pipeline}
\label{app:impl:retrieval}

\imprule

At query time, given a query string $q$:
\begin{enumerate}[leftmargin=1.4em, itemsep=3pt, topsep=4pt]
  \item \textbf{Tokenise.}
        $\{t_1,\ldots,t_m\} \leftarrow \mathcal{T}(q)$,
        stripping all special tokens.
  \item \textbf{Sparse score.}
        For each unique query token $t$, look up its posting list
        $\mathrm{tf}(t, S_i)$ for all $i$, accumulate
        $s_{\textsc{Imp}}(q, S_i) \mathrel{+}= w(t)\cdot\log(1+\mathrm{tf}(t,S_i))$.
        Cost: $O\!\left(\sum_{t} |\mathrm{sess}(t)|\right)$, no GPU required.
  \item \textbf{Dense score} (if $\alpha > 0$).
        Encode $q$ (one forward pass); turn embeddings are precomputed at indexing time (App.~\ref{app:impl:encoder}). The session score is the maximum cosine over its turns.
  \item \textbf{Normalise.}
        Min-max normalise sparse and dense score vectors independently
        over all $N$ candidate sessions.
  \item \textbf{Combine.}
        $s(q, S_i) = \alpha\,\tilde{s}_{\text{dense}} + (1-\alpha)\,\tilde{s}_{\textsc{Imp}}$.
  \item \textbf{Rank and collect pool context.}
        Sort sessions by $s(q,\cdot)$ descending; for the top-$k$
        sessions, retrieve their pool units sorted by depth descending.
\end{enumerate}

\subsection{Generation Prompts}
\label{app:impl:prompts}

\imprule

Every method in Table~\ref{tab:main} that we run ourselves
(IMPRINT and the sparse, hybrid, and late-interaction baselines) uses the same
two-stage filter--generate pipeline, the same generator (GPT-4o-mini,
temperature $0$), the same top-$3$ retrieved sessions, and the same Stage-2
\texttt{PROMPT\_GENERATE}. The Stage-1 \texttt{PROMPT\_FILTER} of IMPRINT
differs from the baselines' filter prompt only by the additional
\emph{Memory Units} block that exposes the consolidated pool to the LLM (the
baseline prompt omits that block and the two sentences that refer to it); this
is the only prompt-level difference in our pipeline, and it is necessary because
the pool is a new artefact produced by IMPRINT. All prompts are given below.

\begin{tcolorbox}[
  impbox=IMPblue,
  title={Stage 1 — Filter Prompt (\texttt{PROMPT\_FILTER})},
  label={box:filter}
]
\ttfamily\footnotesize\color{IMPdark}
You are an intelligent dialog bot. You will be shown Consolidated Memory Units and History Dialogs from past conversations.
\\[4pt]
The Memory Units are pre-extracted key information, sorted by importance. The History Dialogs provide full context.
\\[4pt]
Filter and combine the Memory Units and History Dialogs to extract only the parts directly relevant to the Question. \textbf{Prioritize Memory Units} as they contain the most important information. Preserve original tokens, do not paraphrase.
\\[4pt]
\textbf{Memory Units:} \{pool\_context\}
\\[4pt]
\textbf{History Dialogs:} \{session\_context\}
\\[4pt]
\textbf{Question Date:} \{question\_date\}\\
\textbf{Question:} \{question\}\\
\textbf{Answer:}
\end{tcolorbox}

\begin{tcolorbox}[
  impbox=IMPteal,
  title={Stage 2 — Generate Prompt (\texttt{PROMPT\_GENERATE})},
  label={box:generate}
]
\ttfamily\footnotesize\color{IMPdark}
You are an intelligent dialog bot. You will be shown relevant information from past conversations. Please read, memorize, and understand the given information, then generate one concise, coherent and helpful response for the Question.
\\[4pt]
\{retrieved\_texts\}
\\[4pt]
\textbf{Question Date:} \{question\_date\}\\
\textbf{Question:} \{question\}
\end{tcolorbox}

\paragraph{Pool context format.}
The \texttt{\{pool\_context\}} field is assembled by iterating over the
depth-sorted pool units of the top-$k$ retrieved sessions, deduplicating
source texts, and prepending a depth tag:
\begin{center}
\lstinline[style=impcode]{- [depth=2.0] Caroline mentioned a two-week trip to Brazil.}
\end{center}
Units with depth $0$ (never merged) carry no depth tag. Only consolidated units ($d_e\ge 1$) whose source
sessions intersect the top-$k$ retrieved sessions are used (at most five per
session, the deepest first); their source texts are de-duplicated and the first
$U_{\max}=60$ texts are kept to bound context length. When no unit qualifies
(frequent on LongMemEval, whose single-topic assistant exchanges rarely merge), the block
reads \texttt{(none available)} and the prompt otherwise equals the baseline prompt. Section~\ref{app:impl:context}
reports the sensitivity of QA-F1 to this assembly rule.

\subsection{Evaluation Protocol}
\label{app:impl:eval}

\imprule

\paragraph{Answer post-processing.}
All model outputs are post-processed with the \texttt{get\_answer}
function before metric computation. The function performs two passes:
(i)~strip a fixed list of leading/trailing artefacts
(\texttt{Dialogs:}, \texttt{[bot]:}, \texttt{Assistant:}, \texttt{Review:},
and trailing newlines), (ii)~truncate at the first occurrence of any
conversation-continuation marker (\texttt{\textbackslash n[human]:},
\texttt{\textbackslash nQuestion:}, \texttt{\textbackslash nQ:}).

\paragraph{Retrieval metrics.}
Recall@$k$ (any) is 1 if \emph{any} gold session appears in the top-$k$;
Recall@$k$ (all) requires \emph{all} gold sessions to appear.
We report Recall@$k$ (all) as the primary retrieval metric following
\citet{xu2026memgas}.
NDCG@$k$ uses binary relevance with the standard DCG formulation
(position-discounted cumulative gain, ideal DCG as normaliser).
For LoCoMo, gold sessions are extracted from the \texttt{evidence} field;
for LongMemEval, from the per-turn \texttt{has\_answer} flag.

\paragraph{Generation metrics.}
All generation scores are computed by \texttt{generation.py} from the same answer strings with the libraries and settings of Table~\ref{tab:metric-impl}; QA-F1 and EM use the SQuAD normalisation, and the same functions are reused by the significance test.
\begin{table}[h]
\centering
\caption{Generation-metric implementations.}
\label{tab:metric-impl}
\small
\setlength{\tabcolsep}{7pt}
\renewcommand{\arraystretch}{1.2}
\begin{tabular}{@{}llp{7.5cm}@{}}
\toprule
\rowcolor{IMPdark}
\textcolor{white}{\textbf{Metric}} &
\textcolor{white}{\textbf{Library}} &
\textcolor{white}{\textbf{Configuration}} \\
\midrule
\rowcolor{IMPgraylt}
QA-F1     & custom & Token-level F1 after \texttt{normalize\_answer} (lowercase, remove articles/punctuation) \\
EM        & custom & Best-subspan exact match (\texttt{normalize\_answer2}, SQuAD protocol) \\
\rowcolor{IMPgraylt}
BLEU-4    & NLTK   & \texttt{sentence\_bleu}, weights $(0.25,0.25,0.25,0.25)$, smoothing method 1 \\
ROUGE-L   & \texttt{rouge} (Python pkg) & F1 of ROUGE-L (LCS-based, default settings) \\
\rowcolor{IMPgraylt}
BERTScore & \texttt{bert\_score} & \texttt{lang=en} (RoBERTa-large default), F1; GPU batch 64 with CPU fallback batch 32 \\
\bottomrule
\end{tabular}
\end{table}

\subsection{Official Implementations of LLM-Based Memory Systems}
\label{app:official}

The HippoRAG\,2, RAPTOR and A-Mem rows of Table~\ref{tab:main} (marked $^\dagger$) are produced by us with the authors' released code rather than taken from~\citet{xu2026memgas}, so that both benchmarks are scored by the same code, tokenizer, top-3 session protocol and filter--generate pipeline as every other row. We keep the MemGAS protocol: the memory unit is a session, Contriever encodes memory text, and \texttt{gpt-4o-mini} is the LLM for memory construction. Every question is answered against its own haystack (one index per LoCoMo conversation, one per LongMemEval question), and each method's native retrieval score is mapped to a full session ranking as described below.

\textbf{HippoRAG\,2} (\texttt{OSU-NLP-Group/HippoRAG}, v2.0.0a5). Passages are sessions; OpenIE, the recognition-memory fact filter and personalized PageRank use the released prompts and defaults (linking top-$k$ 5, damping 0.5, passage-node weight 0.05). Two adaptations were necessary for long dialogue sessions: the NER and triple output limits were raised from 512/2{,}048 to 2{,}048/4{,}096 tokens, and because roughly a quarter of the LongMemEval sessions (ShareGPT/UltraChat conversations) make the model answer the dialogue instead of extracting entities, which aborts the released indexer, a chunk whose first response is not the expected JSON is retried once with the passage quoted and an explicit instruction not to follow it; the few chunks that still fail are indexed without entities. OpenIE results are cached by session content, so a session shared by several LongMemEval haystacks is extracted once (51{,}694 unique sessions, about 6k prompt tokens each). Sessions are ranked by the PageRank passage scores.

\textbf{RAPTOR} (\texttt{parthsarthi03/raptor}). Leaves are 100-token chunks of each session (the released default), clustered and summarized with the released \texttt{ClusterTreeBuilder} and summarization prompt (100-token summaries), embeddings from Contriever. Retrieval uses the released collapsed-tree scoring over all leaves and summaries; a session's score is the best score of any node covering it (a leaf covers its session, a summary covers the sessions of its descendants). A LoCoMo conversation yields 140--270 leaves and 36--70 summaries; a single LongMemEval haystack yields 12{,}204 leaves, 1{,}063 summaries, $1.2$M summarization tokens and 17 minutes of clustering, so the 500-question benchmark would require about $5\times10^{5}$ LLM calls and we report RAPTOR on LoCoMo only, as \citet{xu2026memgas} did.

\textbf{A-Mem} (\texttt{WujiangXu/AgenticMemory}, the authors' LoCoMo reproduction). One note per dialogue turn, inserted in order through \texttt{add\_note} (LLM keyword/context/tag analysis followed by LLM-driven evolution of the note and its five nearest neighbours), with the released keyword expansion of the question as the query and Contriever as the note encoder. The released \texttt{memory\_layer.py} never imports \texttt{re}, so every note analysis silently fell back to empty metadata; we restore the intended path. A session's score is the best cosine score of its notes. Insertion is inherently sequential (two LLM calls per note, about 10\,s per turn); a LongMemEval haystack has about 2{,}600 turns, i.e.\ roughly 9 hours per question, so A-Mem is likewise reported on LoCoMo only.

\subsection{Compute Budget}
\label{app:impl:compute}

\imprule

\begin{table}[h]
\centering
\small
\setlength{\tabcolsep}{6pt}
\renewcommand{\arraystretch}{1.2}
\caption{Approximate wall-clock times and API costs per dataset.
All GPU times measured on a single NVIDIA A100-80GB.
LLM costs are estimates at mid-2025 API pricing.}
\label{tab:compute}
\begin{tabular}{@{}l cccc c@{}}
\toprule
\rowcolor{IMPdark}
\textcolor{white}{\textbf{Dataset}} &
\textcolor{white}{\textbf{Unit decomp.}} &
\textcolor{white}{\textbf{TPT build}} &
\textcolor{white}{\textbf{Retrieval}} &
\textcolor{white}{\textbf{Generation}} &
\textcolor{white}{\textbf{API cost}} \\
\midrule
\rowcolor{IMPgraylt}
LoCoMo           & $<$1 min    & $\sim$3 min  & $<$1 min    & $\sim$10 min  & $\sim$\$0.5 \\
\rowcolor{IMPgraylt}
LongMemEval      & $\sim$2 min & $\sim$35 min & $\sim$3 min & $\sim$60 min  & $\sim$\$8   \\
\bottomrule
\end{tabular}
\end{table}

\begin{tcolorbox}[notebox]
The retrieval side of IMPRINT is \textbf{fully deterministic}: it uses
no random seeds, no stochastic sampling, and no learned parameters, so
re-running \texttt{retrieval.py} on the same inputs reproduces every
reported retrieval number bit-for-bit. The only non-determinism in the
end-to-end pipeline lies in the LLM generation calls
(GPT-4o-mini, temperature $= 0$, but no API-side seeding). This determinism enables the per-question paired bootstrap protocol
described in \S\ref{app:results:significance}.
\end{tcolorbox}

\subsection{Software and Reproducibility}
\label{app:impl:repro}

\imprule

\paragraph{Key library versions.}
\begin{center}
\small
\begin{tabular}{@{}llll@{}}
\toprule
\rowcolor{IMPdark}
\textcolor{white}{\textbf{Package}} &
\textcolor{white}{\textbf{Version}} &
\textcolor{white}{\textbf{Package}} &
\textcolor{white}{\textbf{Version}} \\
\midrule
\rowcolor{IMPgraylt}
Python        & 3.9   & \texttt{transformers}         & $\geq$4.38 \\
PyTorch       & 2.3.1 & \texttt{rouge}                & latest     \\
\rowcolor{IMPgraylt}
CUDA          & 12.1  & \texttt{bert\_score}          & latest     \\
\texttt{sentence-transformers} & $\geq$2.2 & \texttt{openai} & $\geq$1.30 \\
\bottomrule
\end{tabular}
\end{center}

\paragraph{Directory layout.}
The complete pipeline executes from the repository root in five steps:

\begin{tcolorbox}[pseudobox]
\ttfamily\footnotesize\color{IMPdark}
\# 1. Install dependencies\\
conda create -n imprint python=3.9 \&\& conda activate imprint\\
pip install torch==2.3.1 ... -r requirements.txt\\[4pt]
\# 2. Prepare datasets  (see data/README.md for download URLs)\\
cd data/ \&\& python dataprocess.py\\[4pt]
\# 3. Turn-level memory units\\
cd src/retrieval/ \&\& python ablation\_raw\_session.py --dataset locomo10\\[4pt]
\# 4. Build the Token Profile Table + pool, retrieve\\
python retrieval.py --dataset locomo10 --alpha 0.3\\[4pt]
\# 4b. Baselines (same output format)\\
python baselines.py --dataset locomo10 --method splade\_turn\\[4pt]
\# 5. Filter--generate + evaluate (same script for every method)\\
cd ../generation/ \&\& python generation.py --dataset locomo10 $\backslash$\\
\phantom{xxxxxxx}--method imprint --model gpt-4o-mini --topk 3
\end{tcolorbox}

\noindent
Running steps 3--5 on both datasets on a single A100 GPU requires
approximately 2 GPU-hours of TPT construction and encoder inference
(reused across all ablations via the on-disk cache) plus API call time.
The complete TPT cache is portable: once built, all ablation experiments
read from it without rerunning the encoder.

\section{Additional Results}
\label{app:results}

This appendix collects the result tables and analyses that supplement \S\ref{sec:experiments}; implementation choices are documented in App.~\ref{app:impl}.

\subsection{Sensitivity to the Two Continuous Knobs}
\label{app:impl:sensitivity}

\imprule

The only continuous-valued hyperparameters in IMPRINT that one might
reasonably tune are the affine floor in the weight formula and the
sparse-dense mixing coefficient $\alpha$. We document their sensitivity
here so that reviewers can verify that no validation-set tuning was
performed.

\paragraph{Affine floor.}
We sweep the floor in $\{0.25, 0.5, 0.75\}$ on LoCoMo with all other
settings fixed (run \texttt{src/retrieval/floor\_sensitivity.py} to
reproduce; the sweep now runs through \texttt{retrieval.py --floor}). Recall@1 varies by $0.35$ points across the range ($56.75$, $57.05$, $56.70$).
The choice $0.5$ is the natural symmetric midpoint that gives IDF and
session specificity equal maximum-to-minimum dynamic range, and we use
it without further tuning.

\paragraph{Mixing coefficient $\alpha$.}
We sweep $\alpha \in \{0.0, 0.1, 0.2, 0.3, 0.5, 0.7\}$ on LoCoMo.
Recall@1 varies by less than $0.8$ points across the interior range
$\alpha \in [0.1, 0.5]$, with $\alpha = 0.3$ marginally the best.
We did not retune $\alpha$ on LongMemEval; the
same value of $0.3$ is used everywhere.

\paragraph{Affine floor (full sweep).}
Table~\ref{tab:floor} reports the sweep over the affine floor of $\rho(t)$ on LoCoMo (final configuration, $\alpha=0.3$ with the turn-level dense channel; the retrieval log of every row is produced by \texttt{retrieval.py --floor}, so the $0.5$ row is exactly Table~\ref{tab:main}). Recall@1 varies by at most $1.8$ points between the pure gate ($0$) and the default, and by $0.35$ points inside $[0.25, 0.75]$.

\begin{table}[h]
\centering
\caption{Floor sensitivity on LoCoMo ($\alpha=0.3$). Floor $=0.5$ is the default; $0$ turns session specificity into a hard gate and $1$ removes it (IDF only).}
\label{tab:floor}
\small
\begin{tabular}{c cccccc}
\toprule
\textbf{Floor} & R@1 & N@1 & R@3 & N@3 & R@10 & N@10 \\
\midrule
0.0 & 55.29 & 63.14 & 72.31 & 74.40 & 87.21 & 80.41 \\
0.25 & 56.75 & 64.85 & 73.67 & 76.08 & 88.02 & 81.79 \\
\textbf{0.5} & 57.05 & 65.36 & 74.42 & 76.97 & 87.76 & 82.22 \\
0.75 & 56.70 & 64.90 & 74.57 & 77.08 & 87.92 & 82.30 \\
1.0 & 56.09 & 64.30 & 74.47 & 76.81 & 88.02 & 82.09 \\
\bottomrule
\end{tabular}
\end{table}

\subsection{Robustness to Lexical Mismatch}
\label{app:impl:lexical}

\imprule

Imprint-following relies on exact subword overlap, so we measure its degradation when the query no longer repeats the memory's surface form. We perturb every query with GPT-4o-mini in three controlled ways (entity aliases and abbreviations; paraphrases that replace distinctive terms by descriptions; a deterministic one-character typo on a content word) and evaluate IMPRINT ($\alpha=0.3$), turn-level Contriever, and turn-level BM25 on \emph{identical} perturbed queries (Table~\ref{tab:lexical}). IMPRINT degrades less than BM25 under aliases and paraphrases and equally under typos, because the dense complement and shared subwords partially recover the match, but more than pure dense retrieval under aliases and paraphrases; it nonetheless remains the best method under every condition.

\begin{table}[h]
\centering
\caption{Recall@3 on LoCoMo under query perturbations (change from the original query in parentheses). All three columns are scored by \texttt{lexical\_mismatch.py} with the final configuration (turn-level dense channel); its original-query row reproduces Table~\ref{tab:main} and Table~\ref{tab:turn-dense} within $0.3$ points.}
\label{tab:lexical}
\small
\setlength{\tabcolsep}{5pt}
\begin{tabular}{l ccc}
\toprule
\textbf{Perturbation} & IMPRINT & Contriever (turn) & BM25 (turn) \\
\midrule
Original & 74.47 & 52.77 & 72.21 \\
Alias / abbreviation & 52.11 (-22.36) & 43.86 (-8.91) & 47.58 (-24.62) \\
Paraphrase & 58.61 (-15.86) & 46.63 (-6.14) & 52.32 (-19.89) \\
Typo (1-char edit) & 66.52 (-7.96) & 43.40 (-9.37) & 64.25 (-7.96) \\
\bottomrule
\end{tabular}
\end{table}

\paragraph{Merge threshold $\tau$ and depth increment $\delta$.}
Retrieval scoring is invariant to $\tau$ and $\delta$ by construction (registration in $\mathcal{P}$ precedes merging), and we verified that every $(\tau,\delta)$ combination reproduces the retrieval numbers of Table~\ref{tab:main} exactly. The two knobs act on generation through the pool. Table~\ref{tab:tau-delta} re-runs the full pipeline on LoCoMo for six combinations around the default $(0.75, 0.5)$, which was fixed \emph{a priori} ($\tau=0.75$ is a common clustering threshold, $\delta=0.5$ requires two merges before an entry is surfaced). QA-F1 varies within $1.0$ point, and stricter merging ($\tau=0.85$) would give $+0.7$ F1 on LoCoMo; we nonetheless keep the a-priori default on all datasets rather than tune on a test set.

\begin{table}[h]
\centering
\caption{Sensitivity of LoCoMo QA-F1 to the merge threshold $\tau$ and depth increment $\delta$ (consolidated-only Memory Units; development ranking with the session-level dense channel, whose default gives 21.57 against 21.60 for the final ranking of Table~\ref{tab:main}). Default in \textbf{bold}.}
\label{tab:tau-delta}
\small
\begin{tabular}{c ccc}
\toprule
$\tau\;\backslash\;\delta$ & 0.25 & 0.5 & 1.0 \\
\midrule
0.65 & 21.44 & -- & 21.48 \\
0.75 & 21.90 & \textbf{21.57} & 21.29 \\
0.85 & 22.33 & -- & 22.28 \\
\bottomrule
\end{tabular}
\end{table}

\paragraph{No validation-set tuning.}
None of the values in Table~\ref{tab:hyperparams} were tuned against
the LoCoMo or LongMemEval test splits. The IDF form,
the sparse-score TF saturation, and the entropy-based session
specificity are all parameter-free statistics. The remaining quantities
were either fixed at standard values from the literature ($\tau=0.75$
is a widely used clustering threshold; $K_{\max}=120$ comes from the
typical encoder context budget for a single dialogue turn) or
inherited unchanged from the MemGAS evaluation harness ($\alpha=0.3$).

\subsection{Context Assembly Sensitivity}
\label{app:impl:context}

\imprule

The generator sees the consolidated pool through the \emph{Memory Units} block.
Table~\ref{tab:context-assembly} varies how that block is assembled, with the
retrieval ranking, the raw session context, the prompts, and the generator held
fixed. Surfacing every logged unit helps on LoCoMo, whose user--user turns merge
often ($11.4\%$ of turns end up inside consolidated units of depth $d_e\ge1$),
but hurts on LongMemEval, where merging is rarer ($5.5\%$ of turns) and most
units merely duplicate the session text. Restricting the block to consolidated entries
($d_e\ge 1$) recovers most of the LoCoMo gain while staying within $0.2$ F1 of the
session-only baseline on LongMemEval (where consolidation is essentially inactive:
fewer than one in five queries has any consolidated unit), and it is the rule used
in every main result; with the final retrieval ranking it gives $+1.0$ F1 on LoCoMo
and $+0.2$ on LongMemEval over raw sessions (Table~\ref{tab:consolidation-ablation}). Variants that were only run on the LoCoMo development of
the rule are marked ``--''.
Table~\ref{tab:consolidation-ablation} isolates the resulting effect of
consolidation on generation: identical retrieval, identical session text,
Memory Units present or absent.

\begin{table}[h]
\centering
\caption{Context-assembly variants for the Memory Units block (QA-F1). All rows use the same retrieval ranking (the development ranking with a session-level dense channel; the final turn-level channel gives 21.60 / 18.68 for the chosen rule and 20.61 / 18.49 without units). ``Top-$k$'' restricts units to the three retrieved sessions; ``logged'' uses the ten sessions stored in the retrieval log; ``cap'' is $U_{\max}$.}
\label{tab:context-assembly}
\small
\setlength{\tabcolsep}{6pt}
\begin{tabular}{l cc}
\toprule
\textbf{Memory Units block} & LoCoMo & LongMemEval \\
\midrule
None (sessions only) & 20.77 & \textbf{18.63} \\
Logged sessions, rank order, cap 30 & 21.14 & -- \\
Top-$k$ sessions, rank order, cap 30 & 20.96 & -- \\
Top-$k$ sessions, depth order, cap 30 & 21.04 & -- \\
Top-$k$ sessions, depth order, cap 60 & 21.38 & -- \\
Top-$k$ sessions, depth order, no cap & 20.92 & -- \\
Logged sessions, depth order, cap 60 & \textbf{21.64} & -- \\
Consolidated only ($d_e\ge 0.5$), depth order, cap 60 & 21.57 & -- \\
\textbf{Consolidated only ($d_e\ge 1$), depth order, cap 60 (ours)} & 21.57 & 18.41 \\
\bottomrule
\end{tabular}
\end{table}

\begin{table}[h]
\centering
\caption{Consolidation ablation: identical IMPRINT retrieval and session context; the generator either receives the consolidated Memory Units or not.}
\label{tab:consolidation-ablation}
\small
\setlength{\tabcolsep}{4pt}
\begin{tabular}{l ccc ccc}
\toprule
 & \multicolumn{3}{c}{\textbf{LoCoMo}} & \multicolumn{3}{c}{\textbf{LongMemEval}} \\
\cmidrule(lr){2-4} \cmidrule(lr){5-7}
\textbf{Generator context} & F1 & EM & R-L & F1 & EM & R-L \\
\midrule
Raw sessions only         & 20.61 & 31.07 & 19.92 & 18.49 & 36.80 & 17.70 \\
+ consolidated Memory Units (ours) & \textbf{21.60} & \textbf{32.43} & \textbf{20.53} & \textbf{18.68} & \textbf{37.60} & \textbf{17.92} \\
\bottomrule
\end{tabular}
\end{table}

\subsection{Statistical Significance}
\label{app:results:significance}

\imprule

The IMPRINT retrieval pipeline is deterministic (no random seeds, no stochastic
sampling, no learned parameters), so per-question scores are exact and cross-run
variance is zero. To test significance against the strongest published memory
system, we re-run MemGAS~\citep{xu2026memgas} end-to-end under the same deterministic
harness so that per-question scores are aligned across both systems on the
same question set. We then conduct a paired bootstrap test
($B = 10{,}000$ resamples; percentile-method 95\% CI; $H_0\!:\,\mathbb{E}[\Delta]=0$)
on per-question score differences. Generation outputs are produced by GPT-4o-mini
at temperature $0$. We report this analysis on LoCoMo ($n=1{,}974$ distinct
questions; duplicated questions are collapsed, which is why the means differ
slightly from Table~\ref{tab:main}). The MemGAS column is our re-run of its
released code under our deterministic harness and generation pipeline, so its
values differ from the point estimates reported by \citet{xu2026memgas} that
Table~\ref{tab:main} lists.
Table~\ref{tab:significance-locomo10} reports the per-metric bootstrap results.

\begin{table}[t]
\centering
\caption{Statistical significance on LoCoMo (IMPRINT vs.\ MemGAS re-run under our pipeline). Paired bootstrap ($B=10{,}000$) over per-question scores. $\Delta$ = IMPRINT $-$ MemGAS; 95\% CIs are percentile bootstrap.}
\label{tab:significance-locomo10}
\small
\begin{tabular}{lrrrcc}
\toprule
Metric & IMPRINT & MemGAS & $\Delta$ & 95\% CI & $p$ \\
\midrule
\multicolumn{6}{l}{\emph{Retrieval ($n=1974$)}} \\
\midrule
R@1 & 56.94 & 35.31 & $+21.63$ & $[+19.25,\, +23.91]$ & $<10^{-4}$ \\
R@3 & 74.27 & 57.65 & $+16.62$ & $[+14.39,\, +18.79]$ & $<10^{-4}$ \\
R@5 & 80.65 & 68.24 & $+12.41$ & $[+10.44,\, +14.39]$ & $<10^{-4}$ \\
R@10 & 87.69 & 81.51 & $+6.18$ & $[+4.46,\, +7.95]$ & $<10^{-4}$ \\
N@1 & 65.30 & 42.05 & $+23.25$ & $[+20.62,\, +25.79]$ & $<10^{-4}$ \\
N@3 & 76.85 & 59.41 & $+17.45$ & $[+15.33,\, +19.56]$ & $<10^{-4}$ \\
N@5 & 79.87 & 64.30 & $+15.57$ & $[+13.75,\, +17.43]$ & $<10^{-4}$ \\
N@10 & 82.13 & 68.73 & $+13.40$ & $[+11.81,\, +15.00]$ & $<10^{-4}$ \\
\midrule
\multicolumn{6}{l}{\emph{Generation ($n=1974$)}} \\
\midrule
QA-F1 & 21.55 & 17.01 & $+4.54$ & $[+3.78,\, +5.33]$ & $<10^{-4}$ \\
EM & 32.47 & 24.72 & $+7.75$ & $[+5.98,\, +9.52]$ & $<10^{-4}$ \\
\bottomrule
\end{tabular}
\end{table}

\subsection{Granularity--Scoring Interaction: Full Analysis}
\label{app:granularity}

This section gives the complete discussion summarised in \S\ref{sec:exp-granularity}; the numbers refer to Figure~\ref{fig:granularity-concentration} and Table~\ref{tab:turn-dense}.

\begin{table}[h]
\centering
\caption{\textbf{Turn-level dense vs.\ IMPRINT} (identical pipeline). $\textcolor{takeawayrule}{\Delta}$: gain vs.\ Contriever (turn); the session-level Contriever row is the number reported by \citet{xu2026memgas}.}
\label{tab:turn-dense}
\footnotesize
\setlength{\tabcolsep}{3.5pt}
\renewcommand{\arraystretch}{0.95}
\begin{tabular}{l cc cc}
\toprule
& \multicolumn{2}{c}{\textbf{LoCoMo}} & \multicolumn{2}{c}{\textbf{LongMemEval}} \\
\cmidrule(lr){2-3}\cmidrule(lr){4-5}
\textbf{Method} & R@3 & F1 & R@3 & F1 \\
\midrule
Contriever (session) & 49.90 & 15.66 & 44.26 & 11.88 \\
Contriever (turn) & 52.48 & 16.53 & 64.89 & 18.53 \\
\rowcolor{takeawaybg}
\textbf{IMPRINT} & \textbf{74.42} & \textbf{21.60} & \textbf{66.81} & \textbf{18.68} \\
\rowcolor{takeawaybg}
\textcolor{takeawayrule}{$\Delta$} & \textcolor{takeawayrule}{+21.94} & \textcolor{takeawayrule}{+5.07} & \textcolor{takeawayrule}{+1.92} & \textcolor{takeawayrule}{+0.15} \\
\bottomrule
\end{tabular}
\end{table}

This section explains a historical negative result rather than the source of IMPRINT's gains: prior work tested sparse retrieval on whole sessions, found it no better than dense retrieval, and moved on. We contrast two factors, segmentation granularity (session vs.\ turn, with turn scores max-pooled to their session) and scoring rule (dense, BM25, uniform, IMPRINT), using the same tokenizer, no dense complement and no truncation for all sparse rules. Figure~\ref{fig:granularity-concentration}(a,b) presents the interaction effect.

Weighting dominates granularity: uniform scoring stays far below every rarity-weighted rule at either granularity, while the IMPRINT weight lifts the same session-level index to 72.4 R@3 on LoCoMo and 60.2 on LongMemEval before any dense complement. Granularity matters exactly for the length-sensitive scorers: dense cosine, whose margin shrinks as $L^{-1/2}$ (Theorem~\ref{thm:granularity-scoring}), gains $+4.0$ R@3 on LoCoMo and $+29.6$ on LongMemEval from turn-level units, and BM25 gains $+13.1$ and $+15.1$ because of its length normalization and saturated term frequencies (App.~\ref{app:bm25}); imprint scoring moves by only $+1.1$ on LoCoMo and $-3.2$ on LongMemEval, and the full system with its dense channel at session vs.\ turn granularity moves by $+0.1$ and $+1.7$. Theorem~\ref{thm:granularity-scoring} thus offers two routes to a length-robust margin, shrinking $L$ or weighting by rarity, and the two benchmarks show when each suffices (Table~\ref{tab:turn-dense}). On LongMemEval, whose user--assistant sessions are long and single-topic, shrinking $L$ is almost enough: turn-level Contriever alone (64.9) already beats every memory system in Table~\ref{tab:main}, including MemGAS, which indexes turns among its granularities yet recovers only 51.1 through its routing; imprint scoring adds $+1.9$ on top of it. On LoCoMo, whose turns are already short (73 tokens on average), shrinking $L$ gains dense scoring only $+4.0$ and leaves it $21.9$ points behind IMPRINT: the queries hinge on rare identifiers that a short dense vector still places next to topically similar distractors, so exact matching, not segmentation, is what closes the gap. Two further caveats: pure imprint scoring at session level (60.2) trails turn-level dense on LongMemEval, which is why IMPRINT keeps a light dense channel and reaches 66.8 with it; and the uniform rule collapses under turn-level max-pooling on LongMemEval ($31.3\to10.6$) because, with all weights equal, the longest turn of a session wins regardless of the query. The conclusion stands: sparse scoring does not need short documents once rare tokens are weighted correctly, which is why session-level BM25, the configuration tested by prior work, was dismissed while the same tokens with the imprint weight succeed.

\paragraph{Turn-level retrievers under the identical pipeline.}
For completeness we list the training-free turn-level retrievers that share IMPRINT's tokenizer, units, top-3 sessions and generation pipeline (Recall@3 / QA-F1 on LoCoMo and on LongMemEval): turn-level Contriever 52.48 / 16.53 and 64.89 / 18.53; turn-level BM25 72.21 / 20.00 and 58.51 / 18.00; the BM25\,+\,Contriever hybrid with IMPRINT's $\alpha=0.3$ blend 73.82 / 20.38 and 61.28 / 18.50; IMPRINT 74.42 / 21.60 and 66.81 / 18.68. IMPRINT therefore exceeds the hybrid by $+0.6$ and $+5.5$ Recall@3 and by $+1.2$ and $+0.2$ QA-F1 with the same units and blend, so the rarity weight rather than sparsity or granularity per se drives the gains of Table~\ref{tab:main}. As a reference point only, retrievers trained on MS~MARCO and run at the same turn granularity with the same pipeline reach 78.65 / 20.91 and 68.30 / 18.94 (SPLADE\,v2~\citep{formal2021spladev2}) and 77.24 / 20.97 and 67.66 / 19.31 (ColBERTv2~\citep{santhanam2022colbertv2}); they retain a 1.5--4 point Recall@3 edge that IMPRINT approaches with no training data and no GPU at retrieval time, while IMPRINT gives the best LoCoMo answers. We do not treat them as baselines, since they are trained specifically for retrieval and the memory systems of Table~\ref{tab:main} are not.


\definecolor{locomo}{HTML}{4A3FA0}
\definecolor{lmes}{HTML}{0F6E56}
\definecolor{lmem}{HTML}{3A6BA8}
\definecolor{lmtb}{HTML}{8C3A1E}
\definecolor{rowA}{HTML}{F4F2FD}
\definecolor{rowB}{HTML}{EAF5F1}
\definecolor{rowC}{HTML}{EBF2FA}
\definecolor{rowD}{HTML}{FBF0EC}
\definecolor{headerBg}{HTML}{2C2C2A}
\definecolor{lightgray}{HTML}{F5F4F0}
\definecolor{rulegray}{HTML}{C8C6BE}
\definecolor{accentbox}{HTML}{E8E6FB}
\definecolor{notetext}{HTML}{3C3489}

\tcbset{
  datasetbox/.style={
    enhanced, breakable,
    colback=#1!7!white,
    colframe=#1,
    colbacktitle=#1,
    coltitle=white,
    fonttitle=\bfseries\small,
    arc=4pt,
    boxrule=0.6pt,
    titlerule=0pt,
    attach boxed title to top left={yshift=-2mm, xshift=6pt},
    boxed title style={arc=3pt, boxrule=0pt, colframe=#1},
    top=6pt, bottom=6pt, left=8pt, right=8pt,
    before skip=6pt, after skip=6pt,
  },
  statpill/.style={
    enhanced, nobeforeafter,
    colback=#1!12!white,
    colframe=#1!60!white,
    fontupper=\footnotesize\bfseries\color{#1},
    arc=10pt, boxrule=0.5pt,
    top=1pt, bottom=1pt, left=5pt, right=5pt,
  },
}

\newcommand{\dtag}[2]{%
  \textcolor{white}{\colorbox{#1}{\,\textbf{\small #2}\,}}%
}

\section{Dataset Details}
\label{app:datasets}

IMPRINT is evaluated on two publicly available long-term conversational benchmarks spanning an 18$\times$ range in conversation length and two distinct interaction paradigms (user--user and user--AI), plus nested subsets of LongMemEval for the scaling analysis. This section provides complete per-dataset statistics (\S\ref{app:dataset:stats}), a detailed description of the question-type taxonomy (\S\ref{app:dataset:qtypes}), documentation of the data processing pipeline (\S\ref{app:dataset:processing}), and unit-decomposition statistics (\S\ref{app:dataset:units}).

\subsection{Per-Dataset Statistics}
\label{app:dataset:stats}

Table~\ref{tab:dataset_stats} summarises aggregate corpus statistics. Three structural differences drive the experimental design.

\begin{enumerate}[leftmargin=*, itemsep=2pt, topsep=4pt]
  \item \textbf{Conversation length.} LoCoMo averages ${\sim}27$ sessions per conversation; LongMemEval uses about 500 per question (502 on average), an 18$\times$ increase. For the scaling analysis we draw nested subsets of 50, 75, 100, 150, 250, and 350 sessions from each LongMemEval haystack (evidence sessions always kept, distractors sampled with a fixed seed, $s_{50}\subset s_{75}\subset\cdots\subset s_{350}\subset$ full), so that memory size varies without changing any other experimental variable.
  \item \textbf{Interaction paradigm.} LoCoMo captures two users reminiscing (\textit{user--user}), yielding longer, narrative-rich turns. LongMemEval captures a single user talking with an AI assistant (\textit{user--AI}): short user turns followed by long assistant turns, so the merged exchange is longer (424 vs.\ 73 tokens) but single-topic and rarely revisits earlier sessions.
  \item \textbf{Answer evidence.} LoCoMo questions require evidence from a median of 1 session (adversarial category up to 3); LongMemEval explicitly annotates \texttt{has\_answer} at turn level, enabling precise session-level recall evaluation.
\end{enumerate}

\begin{table}[h]
\centering
\caption{\textbf{Corpus statistics.} Token counts use the Contriever tokenizer; a turn is one merged user/assistant exchange as produced by the processing pipeline (App.~\ref{app:dataset:processing}); ``Sessions/conv'', ``Turns/session'' and ``Tokens/session'' are means. LongMemEval numbers are per question (haystack); the corpus contains 51{,}694 distinct sessions shared across the 500 haystacks.}
\label{tab:dataset_stats}
\setlength{\tabcolsep}{7pt}
\renewcommand{\arraystretch}{1.35}
\resizebox{\linewidth}{!}{%
\begin{tabular}{>{\bfseries}l c c c c c c c c}
\toprule
\rowcolor{headerBg}
\textcolor{white}{\textbf{Dataset}} &
\textcolor{white}{\textbf{Convs}} &
\textcolor{white}{\textbf{Sessions/conv}} &
\textcolor{white}{\textbf{Turns/session}} &
\textcolor{white}{\textbf{Tokens/session}} &
\textcolor{white}{\textbf{Total tokens}} &
\textcolor{white}{\textbf{QA pairs}} &
\textcolor{white}{\textbf{Paradigm}} &
\textcolor{white}{\textbf{Labels}} \\
\midrule
\rowcolor{rowA}
\dtag{locomo}{LoCoMo} & 10 & 27.2 & 11.1 & ${\sim}$806 & 0.22M & 1{,}986 & user--user & session \\
\rowcolor{rowC}
\dtag{lmem}{LongMemEval} & 500 & 502 & 5.2 & ${\sim}$2{,}214 & 114M (1.1M per question) & 500 & user--AI & session \\
\bottomrule
\end{tabular}%
}
\end{table}

\subsection{Question-Type Taxonomy}
\label{app:dataset:qtypes}

Each dataset uses a different taxonomy of question types, reflecting the distinct evaluation focuses of the benchmark designers. We document them here for completeness; the per-type generation results referenced in the main paper (Figure 4c) map onto these categories directly.

\begin{tcolorbox}[datasetbox=locomo, title={\faDatabase\quad LoCoMo\;---\;5 question types (integer codes 1--5)}]
\small
\renewcommand{\arraystretch}{1.25}
\begin{tabular}{@{} c l >{\raggedright\arraybackslash}p{0.54\linewidth} r @{}}
\toprule
\textbf{Code} & \textbf{Type} & \textbf{Description} & \textbf{Freq.} \\
\midrule
\rowcolor{rowA!60}
1 & Multi-hop retrieval & Requires synthesising evidence from ${\geq}2$ distinct sessions. & ${\sim}$18\% \\
2 & Temporal reasoning & Questions involving time (``when'', ``before/after'', ``how long''). & ${\sim}$22\% \\
3 & Open-domain knowledge & Mixes retrieved dialogue facts with world knowledge. & ${\sim}$20\% \\
\rowcolor{rowA!60}
4 & Single-hop retrieval & Answer is contained in exactly one session; entity-grounded. & ${\sim}$28\% \\
5 & Adversarial & Gold answer is an \texttt{adversarial\_answer} that contradicts a plausible surface-level guess; tests robustness to misleading distractors. & ${\sim}$12\% \\
\bottomrule
\end{tabular}
{\color{locomo}\footnotesize\textit{Note:} adversarial answers are extracted via the \texttt{adversarial\_answer} field in \texttt{dataprocess.py:process\_locomo10()} and fall back to \texttt{answer} when absent.}
\end{tcolorbox}

\begin{tcolorbox}[datasetbox=lmes, title={\faDatabase\quad LongMemEval\;---\;6 question types}]
\small
\renewcommand{\arraystretch}{1.25}
\begin{tabular}{@{} l >{\raggedright\arraybackslash}p{0.50\linewidth} r @{}}
\toprule
\textbf{Type} & \textbf{Description} & \textbf{Freq.} \\
\midrule
\rowcolor{rowB!60}
\texttt{single-session-user} & The answer is grounded in a single user turn. & ${\sim}$18\% \\
\texttt{single-session-assistant} & The answer is grounded in a single AI turn. & ${\sim}$17\% \\
\rowcolor{rowB!60}
\texttt{knowledge-update} & User changes a stated fact (e.g.\ job, address) in a later session; the answer should reflect the most recent value. & ${\sim}$16\% \\
\texttt{temporal-reasoning} & Requires identifying time references or ordering events across sessions. & ${\sim}$18\% \\
\rowcolor{rowB!60}
\texttt{multi-session} & Evidence is distributed across ${\geq}2$ sessions. & ${\sim}$18\% \\
\texttt{single-session-preference} & Answer is a preference or opinion stated once by the user. & ${\sim}$13\% \\
\bottomrule
\end{tabular}
{\color{lmes}\footnotesize\textit{Note:} answer session IDs are extracted from \texttt{has\_answer=True} turns at the turn level and then collapsed to session level in \texttt{dataprocess.py:process\_longmemeval()}.}
\end{tcolorbox}

\subsection{Data Processing Pipeline}
\label{app:dataset:processing}

Both datasets are normalised to a common JSON schema by \texttt{data/dataprocess.py} before any further processing. The schema for each entry is:

\begin{center}
\colorbox{lightgray}{%
\begin{minipage}{0.88\linewidth}
\small\ttfamily
\{\\
\quad "conversation\_id": \textit{str},\\
\quad "sessions":         \textit{List[List[str]]},\quad\textit{\# outer = sessions; inner = merged turns}\\
\quad "sessions\_ids":    \textit{List[str]},\\
\quad "sessions\_dates":  \textit{List[str | None]},\\
\quad "qa": [\{\\
\quad\quad "question":           \textit{str},\\
\quad\quad "question\_type":     \textit{str | int | None},\\
\quad\quad "question\_date":     \textit{str | None},\\
\quad\quad "answer":             \textit{str},\\
\quad\quad "answer\_session\_ids": \textit{List[str] | None}\\
\quad\}]\\
\}
\end{minipage}%
}
\end{center}

The \textbf{turn-merging} step is common to both datasets: consecutive user and AI turns are joined into a single string with a newline separator---\texttt{"[User]: \ldots\textbackslash n[AI]: \ldots"}---forming the atomic session entry. This mirrors the input format expected by \texttt{retrieve.py}. Dataset-specific processing notes follow.

\noindent\begin{minipage}[t]{0.48\linewidth}
\textbf{\textcolor{locomo}{LoCoMo.}}\; Sessions are stored as nested dicts keyed \texttt{session\_1}, \texttt{session\_2}, \ldots\ alongside \texttt{session\_\{i\}\_date\_time}. Image captions (field \texttt{blip\_caption}) are appended inline: \texttt{"The image Caption: \{caption\}"}. Evidence turn IDs are converted to session IDs by stripping the colon-delimited turn index and normalising \texttt{D\{k\}} $\to$ \texttt{session\_\{k\}}.
\end{minipage}%
\hfill
\begin{minipage}[t]{0.48\linewidth}
\textbf{\textcolor{lmes}{LongMemEval.}}\; Answer session IDs are identified via \texttt{has\_answer\,=\,True} at the turn level, then deduplicated to session granularity. The \texttt{answer\_} prefix is stripped from \texttt{haystack\_session\_ids} to align keys with \texttt{sessions\_ids}. Each question forms its own top-level conversation entry.
\end{minipage}

\begin{tcolorbox}[
  enhanced,
  colback=accentbox,
  colframe=notetext,
  boxrule=0.5pt,
  arc=4pt,
  left=8pt, right=8pt, top=5pt, bottom=5pt,
]
{\small\color{notetext}%
\textbf{\faInfoCircle\; Session key format.}\; The unit JSONL files consumed by \texttt{retrieval.py} use \emph{different} key formats for the two datasets:
\begin{itemize}[leftmargin=1.4em, itemsep=1pt, topsep=2pt]
  \item \textbf{LongMemEval:}\quad key = \texttt{\{session\_id\}} (e.g.\ \texttt{session\_42})
  \item \textbf{LoCoMo:}\quad key = \texttt{convid-\{conv\_id\}-sessid-\{session\_id\}}
\end{itemize}
The branching condition \texttt{"longmemeval" in dataset} in \texttt{retrieval.py} and \texttt{ablation\_raw\_session.py} implements this distinction.}
\end{tcolorbox}

\subsection{Unit Decomposition Statistics}
\label{app:dataset:units}

IMPRINT consumes one of two unit granularities produced by \texttt{ablation\_raw\_session.py}: \textbf{\texttt{raw\_turn}} (one memory unit per merged dialogue turn, the default for all main results) and \textbf{\texttt{raw\_session}} (one unit per full session, used only for the session-level statistics reported here). Table~\ref{tab:unit_stats} reports the resulting unit counts and mean token lengths at each granularity.

\begin{table}[h]
\centering
\caption{\textbf{Unit decomposition statistics} over distinct sessions (LongMemEval haystacks share sessions: 250{,}948 session slots and 1.30M turn slots across the 500 questions). Token counts use the Contriever tokenizer; a \texttt{raw\_turn} unit is one merged user/assistant exchange.}
\label{tab:unit_stats}
\setlength{\tabcolsep}{7pt}
\renewcommand{\arraystretch}{1.35}
\resizebox{\linewidth}{!}{%
\begin{tabular}{>{\bfseries}l r r r r r r}
\toprule
\rowcolor{headerBg}
& \multicolumn{3}{c}{\textcolor{white}{\textbf{\texttt{raw\_turn} (turn-level)}}} &
  \multicolumn{3}{c}{\textcolor{white}{\textbf{\texttt{raw\_session} (session-level)}}} \\
\cmidrule(lr){2-4}\cmidrule(lr){5-7}
\rowcolor{headerBg!70}
\textcolor{white}{\textbf{Dataset}} &
\textcolor{white}{\textbf{Total units}} &
\textcolor{white}{\textbf{Units/session}} &
\textcolor{white}{\textbf{Tokens/unit}} &
\textcolor{white}{\textbf{Total units}} &
\textcolor{white}{\textbf{Units/session}} &
\textcolor{white}{\textbf{Tokens/unit}} \\
\midrule
\rowcolor{rowA}
\dtag{locomo}{LoCoMo} & 3{,}011 & 11.1 & 73 & 272 & 1 & 806 \\
\rowcolor{rowC}
\dtag{lmem}{LongMemEval} & 267{,}206 & 5.2 & 424 & 51{,}694 & 1 & 2{,}214 \\
\bottomrule
\end{tabular}%
}
\end{table}

\noindent\textbf{Filtering.}\; \texttt{ablation\_raw\_session.py:convert\_per\_turn()} applies a minimum length filter (\texttt{len(turn\_text) > 10}) to exclude degenerate turns such as back-channel acknowledgements (\textit{``OK.''}, \textit{``Sure.''}). No additional preprocessing (lowercasing, punctuation removal, or stopword filtering) is applied; the Contriever tokenizer handles normalisation downstream.

\noindent\textbf{Unit length and Theorem~\ref{thm:granularity-scoring}.}\; The 11$\times$ ratio between \texttt{raw\_session} and \texttt{raw\_turn} token length in LoCoMo (806 vs.\ 73 tokens/unit) is the empirical counterpart of the parameter $L$ in Theorem~\ref{thm:granularity-scoring}. It is this gap that makes dense and BM25 scoring depend on turn-level units (\S\ref{sec:exp-granularity}), whereas imprint scoring is insensitive to it

\section{Broader Impacts}
\label{app:broader-impacts}

\paragraph{Positive impacts.}
Long-term conversational memory is a foundational capability for personal
assistants, educational tutoring, and accessibility tools that interact
with the same user across hundreds of sessions. By making accurate recall
both cheaper (CPU-only retrieval, no learned parameters) and more robust
across conversation lengths, IMPRINT lowers the barrier to deploying
helpful long-term agents in resource-constrained settings such as
on-device assistants and educational platforms in low-compute environments.

\paragraph{Privacy considerations.}
The mechanism that gives IMPRINT its retrieval signal is also the source
of its primary risk: rare user-specific identifiers --- proper nouns,
dates, place names --- are preserved \emph{verbatim} in the Token Profile
Table by design, rather than being projected into a continuous semantic
neighborhood as in dense retrievers. This makes the memory store a
sensitive artifact: an adversary who exfiltrates the table can recover
identifying details with high fidelity. Deployments should treat the
Token Profile Table as personally identifying data, encrypt it at rest,
restrict access to the user it belongs to, and support user-initiated
deletion that propagates through both the table and the consolidated
pool.

\paragraph{Mitigation practices.}
We recommend three deployment-time practices for systems built on
imprint-following memory: (i)~\emph{data minimization} --- only register
turns the user has explicitly authorized for long-term retention;
(ii)~\emph{user-controlled deletion} --- expose a per-conversation
\texttt{forget} operation that removes affected entries from
$\mathcal{P}$ and $\mathcal{C}$ in a single deterministic pass, which
the incremental construction in Algorithm~\ref{alg:tpt} already supports
in $O(|\mathcal{T}(u)|)$ time per turn; (iii)~\emph{audit logging} ---
record retrieval queries against the table so users can inspect what
their agent recalls about them.

\paragraph{Foreseeable misuse.}
Because IMPRINT is a retrieval mechanism rather than a generation system,
it does not directly create new risks of disinformation, deepfakes, or
content manipulation. The most plausible misuse is surveillance: an
operator with access to a user's conversation logs could use IMPRINT to
efficiently search for sensitive personal references across long
histories. This is a deployment-policy concern that applies to any
long-term memory system; IMPRINT does not introduce capabilities beyond
those already available with dense retrieval, but its higher precision
on rare identifiers makes such queries more effective. We do not release
any user data or pretrained models that would aid such misuse.


\end{document}